\documentclass[sigconf,nonacm]{acmart}
\AtBeginDocument{%
  }

\usepackage[utf8]{inputenc}
\usepackage[T1]{fontenc}
\usepackage{subfiles}
\usepackage{multirow}
\usepackage{booktabs}

\usepackage{mathtools}
\usepackage{pdfpages}
\usepackage{url}
\usepackage{listings}
\usepackage{comment}
\usepackage[linesnumbered]{algorithm2e}
\usepackage{algpseudocode}
\usepackage{graphicx}
\usepackage{multicol}
\usepackage[font=small]{caption} %
\usepackage{subcaption}
\usepackage{pifont}
\usepackage{enumitem}
\usepackage{footmisc}
\usepackage{nicefrac}

\algblock{Input}{EndInput}
\algnotext{EndInput}
\algblock{Output}{EndOutput}
\algnotext{EndOutput}

\newtheorem{theorem}{Theorem}

\begin{document}

\title{Arma: a high-performance BFT ordering service for Chaguar}
\author{Yoav Tock}
\email{tock@il.ibm.com}
\affiliation{%
  \institution{IBM Research}
  \city{Haifa}
  \country{Israel}
}

\author{Hagar Meir}
\email{Hagar.Meir@ibm.com}
\affiliation{%
  \institution{IBM Research}
  \city{Haifa}
  \country{Israel}
}

\author{Dor Katzelnick}
\email{Dor.Katzelnick@ibm.com}
\affiliation{%
  \institution{IBM Research}
  \city{Haifa}
  \country{Israel}
}

\author{May Rosenbaum}
\email{May.Buzaglo@ibm.com}
\affiliation{%
  \institution{IBM Research}
  \city{Haifa}
  \country{Israel}
}

\author{Natalie Morad}
\email{Natalie.Morad@ibm.com}
\affiliation{%
  \institution{IBM Research}
  \city{Haifa}
  \country{Israel}
}

\author{Yacov Manevich}
\authornote{Work done while author was in IBM Research, Zurich}
\email{yacov.manevich@gmail.com}
\affiliation{%
  \institution{IBM Research}
  \city{Zurich}
  \country{Switzerland}
}

\renewcommand{\shortauthors}{Tock et al.}

\begin{abstract}
Chaguar (formerly Fabric-X) is a fundamental re-architecture of Hyperledger Fabric, which is geared towards high-performance, high-volume financial systems for digital asset trading.
Chaguar introduces a new ordering service based on Arma, a scalable high-performance Byzantine Fault Tolerant ordering protocol.
Arma achieves its scalability and performance by separating the validation and dissemination of transactions from consensus, limiting consensus to ordering compact metadata.
It further improves performance by pipelining processing across four stages and sharding batching operations across independent hardware. This architecture enables the distribution of compute and storage resources for transaction processing across multiple machines, and avoids bandwidth bottlenecks in the consensus stage. In addition, it improves upon the Hyperledger Fabric protocol by eliminating the inefficiency of having to include multiple certificates in each transaction, substantially reducing the bandwidth requirements for networking and storage. 

We implemented the Chaguar ordering service and the underlying Arma ordering protocol, and published it as open source as part of Linux Foundation Decentralized Trust (\url{https://github.com/Chaguar/orderer}). 
We evaluated the ordering service across realistic deployments and workloads derived from a UTXO-based CBDC application. 
Our results reveal that the new ordering service achieves a throughput of hundreds of thousands of transactions per second, up to two orders of magnitude higher than prior Hyperledger Fabric deployments. 
For example, a system with seven parties (organizations) and two shards achieves over 250K TPS; increasing the number of shards to four yields close to 400K TPS. 

\end{abstract}



\maketitle

\section{Introduction}
\label{sec:intro}

Distributed systems that support multi-party transaction processing form the backbone of many modern infrastructures, including payment systems, inter-organizational workflows, and regulated digital assets. These systems impose stringent requirements on the underlying network: high throughput, low and predictable latency, fault isolation across administrative domains, and robust tolerance to Byzantine failures. Designing systems that satisfy these requirements at scale remains a fundamental challenge~\cite{Performance-Permissioned,Comparative-Analysis}.

Permissionless blockchains (e.g., Solana~\cite{solana}) and permissioned platforms (e.g., R3~Corda~\cite{r3-corda} and Hyperledger Besu~\cite{besu}) are prominent instances of such systems.
Among them, Hyperledger Fabric~\cite{github-fabric} provides a modular transaction processing architecture with pluggable components for execution, ordering, and validation. In particular, Fabric's execute-order-validate (EOV) model decouples speculative execution from consensus, enabling concurrency and flexible application logic. This architecture is well suited for high-performance transactional workloads. In practice, however, existing Fabric deployments are constrained by scalability bottlenecks in the ordering service and in the peer, which ultimately bound end-to-end throughput~\cite{fabricx_sigmod,fastFabric,xox,sparsePeer,txper}.

\subsection{Ordering as a System Bottleneck}

The ordering service is a critical integral component responsible for establishing a total order of transactions and disseminating this order to downstream validation and commit logic. In Hyperledger Fabric, earlier production deployments, like Fabric~v2.5~\cite{fabric-release-v2.5}, relied on crash-fault-tolerant (CFT) orderers, e.g., Raft~\cite{Raft}, suitable for cooperative environments. More recent versions, such as Fabric~v3~\cite{fabric-release-v3}, introduce Byzantine fault-tolerant (BFT) ordering.

While these BFT protocols provide strong safety and liveness guarantees under adversarial conditions, they do not scale efficiently as load or deployment size increases. 
Throughput is limited by three key factors:
(i) leader-centric dissemination,
(ii) ordering of full transaction payloads, and
(iii) tightly coupled protocol stages.
As the number of ordering nodes grows, coordination overhead increases faster than available compute and network capacity, preventing horizontal scalability.

These limitations are not unique to Fabric. Prior work on replicated state machines and distributed databases has long identified dissemination bandwidth and sequential protocol structure as dominant bottlenecks. 
In the database community, systems such as Calvin~\cite{calvin} decouple transaction ordering from execution, introducing a sequenced and pipelined architecture that separates ordering and execution to improve scalability. 
While prior systems such as Narwhal and Tusk~\cite{NarwhaleAndTusk} focus on improving consensus-layer scalability in isolation, Arma demonstrates how these ideas can be incorporated into a complete ordering service that preserves compatibility with Fabric and supports real-world deployment requirements.

\subsection{Motivation and Design Objectives}

Large-scale transactional systems motivated by financial and regulated applications demand throughput on the order of hundreds of thousands of transactions per second with reasonable delay (latency of about one second), deployment across multiple administrative domains, and resilience to Byzantine faults across domains. Achieving these goals requires rethinking the ordering service not as a monolithic consensus engine, but as a scalable  pipeline composed of specialized stages.

An effective ordering service should satisfy the following design goals:
(i) minimize the amount of data processed by consensus by separating dissemination from ordering,
(ii) enable parallelism through pipelining and sharding,
and (iii) integrate cleanly with existing execution and validation components.

\subsection{Chaguar Orderer and Arma}

This paper focuses on the ordering service of Chaguar (formerly Fabric-X~\cite{fabricx_sigmod}) and its underlying ordering protocol, \emph{Arma}. Arma is a Byzantine fault-tolerant ordering protocol designed explicitly for horizontal scalability in permissioned transaction processing systems. The core consensus protocol is SmartBFT~\cite{SmartBFT}, which Arma uses as a black box.

Arma decomposes the ordering service into a sequence of decoupled stages --- routing, batching, consensus, and assembly --- that operate concurrently. Consensus is performed over compact cryptographic digests rather than full transactions, substantially reducing communication overhead. Independent shards process disjoint subsets of transactions in parallel, allowing throughput to scale with additional resources.

In Chaguar, each logical ordering node is realized as an \emph{Arma party}, a collection of cooperating components that together represent a single Byzantine fault domain. This design preserves Fabric's trust and governance assumptions while enabling the ordering service to scale independently of downstream validation and commit logic, in contrast to Fabric's more monolithic design.

\subsection{Contributions}
The main contributions of this paper are:
\begin{itemize}
    \item We provide a detailed description of the Arma architecture, along with its underlying protocols and algorithms.
    \item We formally define the BFT properties satisfied by Arma and provide proofs of these properties.
    \item We demonstrate that the resulting design sustains hundreds of thousands of transactions per second in realistic deployments.
    \item We evaluate the Fabric orderer and compare it with Arma, showing that Arma achieves up to two orders of magnitude higher performance.
\end{itemize}
An earlier version of the Arma protocol, with a standalone prototype and a prototype integrated into Hyperledger Fabric, appeared as a preprint~\cite{manevich2024armaV2}. The Fabric-X paper~\cite{fabricx_sigmod} is a platform paper: it presents advances in the programming model, cryptographic techniques, the new ordering service (Arma) and a new committer (peer), and describes the Arma architecture and capabilities as an ``extended abstract''. This paper is focused on Arma: how it is built, why it is correct, and how it performs, with enough detail for a reader to evaluate its correctness. New here are Algorithms~\ref{alg:primbatcher}--\ref{alg:assembler} and the protocol specifications (Sections~\ref{sec:batching}--\ref{sec:assembly}); the analysis of pending and orphaned BAFs and of equivocation; reconfiguration (Section~\ref{sec:reconfig}); the system model, theorems and proofs (Section~\ref{sec:bft-prop}); the multi-continent study (Figure~\ref{fig:arma_geo}); the comparison with Fabric and the TPS/machine/party efficiency analysis (Figure~\ref{fig:experiment_fabric_throughput} and Section~\ref{sec:fabric-orderer}); and the signature-verification and batching-parameter studies. Together, these new contributions are a significant addition to what was previously published in short form. Figures~\ref{fig:arma-1party} and~\ref{fig:arma-arch} are reproduced from~\cite{fabricx_sigmod}, and the results in Figures~\ref{fig:arma_sdc}, \ref{fig:arma_mdc}, \ref{fig:experiment_arma_tx_size} and~\ref{fig:experiment_arma_fail} also appear there.

\subsection{Paper Outline}
The remainder of this paper is organized as follows.
Section~\ref{sec:background} provides the necessary background.
Section~\ref{sec:arch} introduces the novel Arma architecture, while Section~\ref{sec:protocols} presents its underlying protocols and algorithms.
Section~\ref{sec:bft-prop} outlines the BFT properties of Arma and provides formal proofs.
In Section~\ref{sec:eval}, we present a comprehensive evaluation of Arma and compare it with the Fabric orderer.
Finally, Section~\ref{sec:related} discusses related work, and Section~\ref{sec:conclusion} concludes the paper.

\section{Background}
\label{sec:background}

\paragraph{\textbf{Hyperledger Fabric \& Chaguar}}
Hyperledger Fabric (HLF) is a permissioned blockchain platform designed for enterprise use, following the \emph{execute-order-validate} paradigm. 
In this architecture, transactions are first executed (endorsed) by peers, then ordered into blocks, and finally validated and committed to the ledger. 

Chaguar (formerly Fabric-X~\cite{fabricx_sigmod}) is a re-architecture of HLF aimed at addressing scalability bottlenecks and enabling high-throughput applications such as central bank digital currencies (CBDCs). 
In contrast to the monolithic design of Fabric, Chaguar decomposes the peer into independently scalable microservices for endorsement, validation, and commitment, thereby improving resource utilization and parallelism.
These architectural changes preserve Fabric's programming model while significantly improving scalability and throughput.

A key component of Chaguar is its redesigned ordering service, which departs from traditional approaches by emphasizing resource disaggregation and scalability. 
This shift reflects the need to overcome limitations of existing ordering services in terms of throughput and resource utilization.
As a result, Chaguar achieves substantial throughput improvements while maintaining Byzantine fault tolerance, making it suitable for large-scale, high-performance blockchain deployments.

Similar to the Fabric ordering service, the Chaguar Orderer exposes an Atomic Broadcast API, through which clients or endorsers submit transactions for ordering. This API is also used by administrators to submit configuration transactions.
In addition, the Chaguar Orderer provides a delivery service, as in Fabric, which allows the scalable committer to pull ordered blocks for validation and commitment.

In line with Fabric's transaction flow, transactions submitted to the Chaguar Orderer carry signatures from both the submitting client and the endorsing peers. 
However, the ordering service only verifies the client's signature, ensuring that submitted transactions are well-formed and authenticated, while avoiding the overhead of full validation at this stage. 
Endorsement policy verification and concurrency checks (e.g., MVCC validation) are deferred to the scalable committer, which plays a role analogous to a peer in Fabric. 
This separation preserves the \emph{execute-order-validate} paradigm, where ordering remains lightweight and validation is performed downstream.

\paragraph{\textbf{The Ordering Service and SmartBFT}}
The ordering service is a central component that establishes a total order of transactions and ensures consistency across the distributed ledger. 
It receives endorsed transactions, batches them into blocks, and disseminates an ordered stream of blocks to peers.
Earlier versions of Fabric relied on crash fault-tolerant (CFT) consensus mechanisms such as Raft~\cite{Raft}, whereas Fabric~v3 introduces a Byzantine fault-tolerant (BFT) ordering service~\cite{fabric-release-v3} based on the SmartBFT consensus library~\cite{SmartBFT}, enabling the system to tolerate malicious failures in addition to crashes. 

SmartBFT~\cite{SmartBFT} is a state machine replication protocol inspired by BFT-SMaRt~\cite{BFT-SMaRT}, providing total-order broadcast and view-change mechanisms tailored for blockchain deployments. 
It integrates into Fabric's modular ordering service. BFT ordering enables the system to tolerate up to a threshold of malicious nodes while preserving safety and liveness, thus extending Fabric's applicability to high-assurance environments.

\paragraph{\textbf{BFT Consensus and Scalability Challenges}}
Byzantine fault-tolerant (BFT) consensus protocols are central to achieving strong consistency in adversarial environments. 
Classical consensus protocols, such as Paxos~\cite{Paxos} for crash faults and PBFT~\cite{PBFT} for Byzantine faults, typically adopt a monolithic design, where each replica executes all protocol tasks within a single node. 
This approach is also taken by SmartBFT~\cite{SmartBFT} and by the preceding work of BFT-SMaRt~\cite{BFT-SMaRT}.
In addition, SmartBFT's design favors simplicity and makes limited use of pipelining. 
While this simplifies reasoning and implementation, it limits scalability due to network bandwidth and computation bottlenecks. 
Recent research, e.g., Narwhal and Tusk~\cite{NarwhaleAndTusk}, has explored techniques to improve scalability, including separating transaction dissemination from agreement, reducing communication overhead, and exploiting parallelism.

\paragraph{\textbf{Transaction size as a stringent requirement}}
In Fabric, each transaction must carry multiple signatures, for the submitting client and each endorser (peer), and their corresponding X.509 certificates. 
A standard Fabric transaction size is $\approx$~3.5~KB, as each X.509 certificate is around 800~B, and there is typically one client and 3 endorsers.
This creates significant network bandwidth and storage overhead, especially when running a BFT consensus protocol across multiple nodes in different locations, where each transaction is sent multiple times to all nodes and stored by all.
Chaguar uses \emph{known certificates} where all certificates are stored in configuration blocks and the transactions carry only references to these known certificates, reducing the transaction size to only about 300~B, which is the typical transaction size in Chaguar.

\section{Architecture}
\label{sec:arch}

\begin{figure}[tp]
	\centering
	  \includegraphics*[width=1.0\columnwidth]{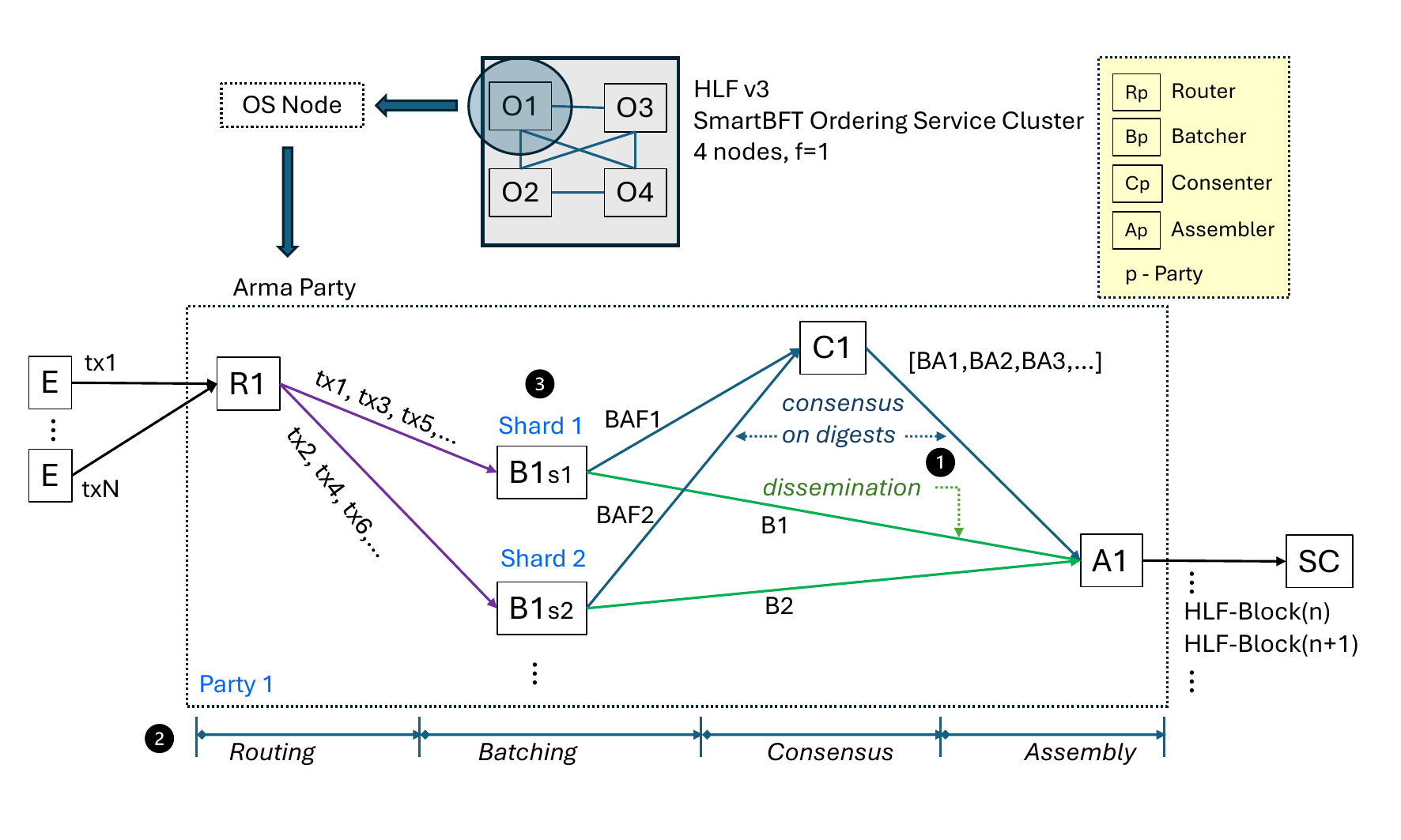}
	\caption{
      The composition of an Arma \textbf{party} with 2 shards. (Reproduced from \cite{fabricx_sigmod}.)
}
    \Description{Arma-One-Party}
	\label{fig:arma-1party}
\end{figure}

\begin{figure}[tp]
	\centering
	\includegraphics*[width=1.0\columnwidth]{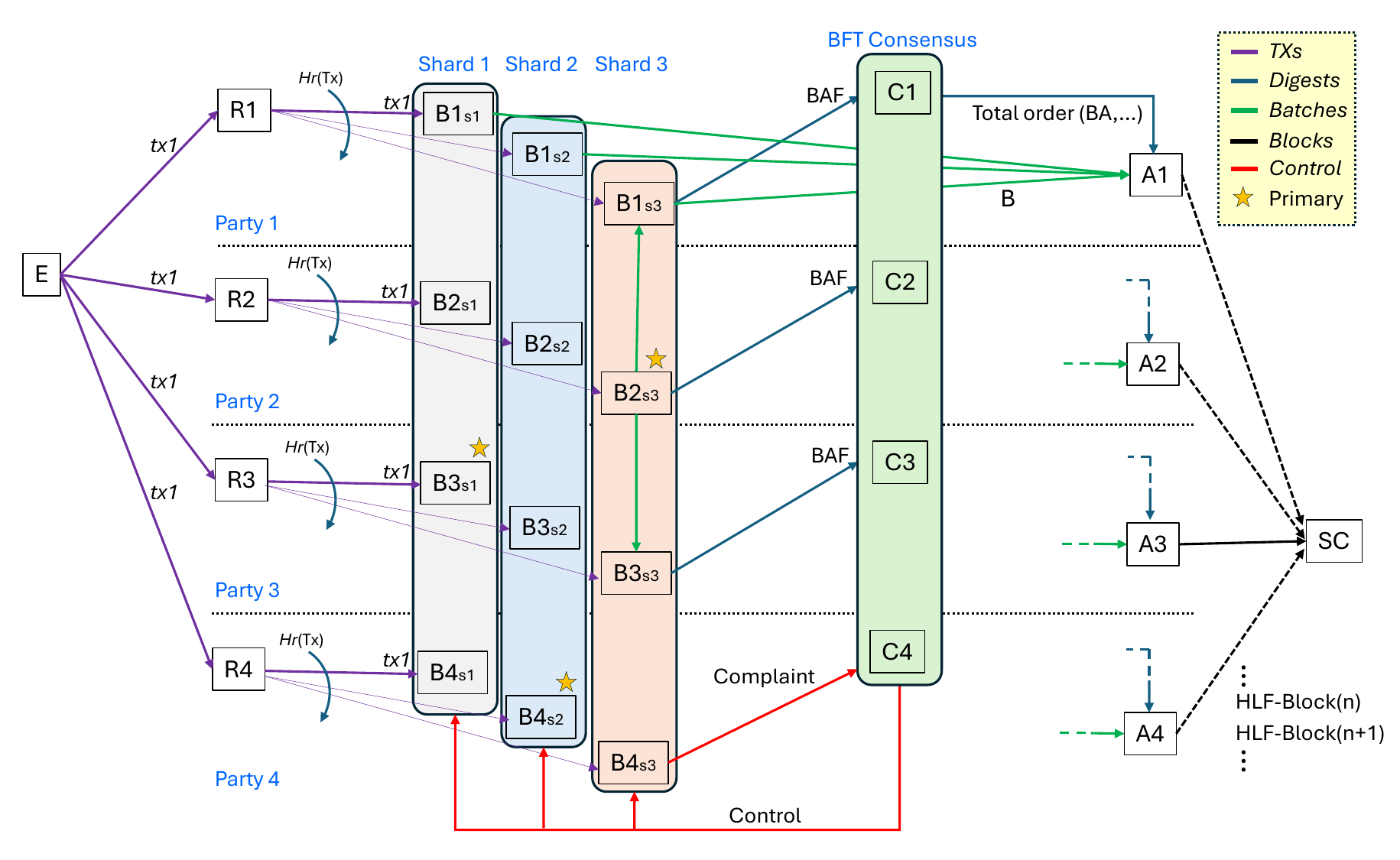}
	\caption{Arma architecture and communication patterns, with 4 parties and 3 shards.
    (Reproduced from \cite{fabricx_sigmod}.)
    }
    \Description{Arma-Architecture}
	\label{fig:arma-arch}
\end{figure}

This section describes the architecture of the Chaguar ordering service, which builds upon Arma --- a scalable, high-throughput Byzantine Fault-Tolerant (BFT) ordering protocol. The redesigned ordering service aims to deliver substantially higher throughput while maintaining acceptable latency for CBDC scenarios, and remains largely compatible with the existing Hyperledger Fabric APIs.

In Fabric v3, the BFT ordering service relies on a cluster of $n \geq 3f+1$ Ordering Service Nodes (OSNs) to tolerate up to $f$ Byzantine faults, leveraging the SmartBFT library. In contrast, Arma replaces each monolithic OSN with a \emph{party}, which is a set of components that are mutually trusted and are operated by a single organization (see Figure~\ref{fig:arma-1party}). A party is treated as the basic failure unit: any fault in one of its components renders the entire party faulty. As in standard BFT designs~\cite{BFT-blockchain-survey2022}, Arma tolerates $f$ faulty parties provided that $n \geq 3f+1$.

Arma achieves improved performance through three key principles. First, it decouples transaction dissemination from ordering by ordering compact digests rather than full transaction payloads, thereby reducing network overhead (Figure~\ref{fig:arma-1party}~\ding{202}). Second, it introduces pipelining by dividing the ordering workflow into stages that execute concurrently (Figure~\ref{fig:arma-1party}~\ding{203}). Third, it partitions processing across multiple shards, enabling parallel execution (Figure~\ref{fig:arma-1party}~\ding{204}). Together, pipelining and sharding increase concurrency and enable the system to scale more effectively with additional hardware resources. These techniques are established and predate Narwhal and Tusk~\cite{NarwhaleAndTusk}: for example, PBFT~\cite{PBFT-TOCS} runs agreement on request digests, and Yin et al.~\cite{Yin-SOSP03} separate agreement from execution.

As illustrated in Figure~\ref{fig:arma-1party}, each Arma party contains four components: a router (R), one or more batchers (B), a consenter (C), and an assembler (A). Endorsing clients (E) submit transactions to the router, which distributes them across shards and forwards them only to the corresponding batcher within the same party. Batchers group transactions into batches (e.g., B1, B2) and generate batch attestation fragments (BAFs), which consist of a digest and associated metadata (e.g., BAF1, BAF2). These BAFs are collected by the consensus layer, which produces a total order over batch attestations (BAs). The assembler receives both the ordered BAs and the corresponding full batches, and constructs Hyperledger Fabric (HLF) blocks according to the consensus-defined order. These blocks are subsequently made available to the scalable committer (SC).

Each component corresponds to a specific stage in the processing pipeline: (1) the \emph{router} validates and forwards transactions; (2) the \emph{batcher} aggregates transactions, replicates batches, and submits their digests for ordering; (3) the \emph{consenter} participates in ordering the BAs; and (4) the \emph{assembler} builds blocks from ordered batches. To enhance scalability, the transaction space is partitioned into equally sized \emph{shards}, with each party operating one batcher per shard. For example, with three shards (Figure~\ref{fig:arma-arch}), each party consists of a router, three batchers, a consenter, and an assembler. This modular design allows each party to utilize more hardware resources than a single monolithic node and enables more precise allocation of compute, storage, and network capacity across roles.

Figure~\ref{fig:arma-arch} depicts an Arma deployment with four parties and three shards, along with its communication patterns. A correct client submits transactions to all parties. Routers validate incoming transactions and assign them to shards based on a hash function $H_r$. Within each shard, one batcher acts as the \textit{primary}, while the others serve as \textit{secondary} batchers. The primary batcher (e.g., $B2_{s3}$ in shard 3) groups transactions into batches, persists them, and disseminates them to the secondary batchers. After storing a batch, batchers send the corresponding BAF to the consensus cluster.

Once a sufficient number of BAFs is collected, the consensus layer establishes a total order of BAs. This layer is implemented as a replicated state machine using SmartBFT and also provides control functionality for shard management. Assemblers then match the ordered BAs with the corresponding full batches, construct HLF blocks, append them to their ledgers, and expose them to the scalable committer (SC). If a batcher (e.g., $B4_{s3}$ in shard 3) detects potential misbehavior of the primary, it can issue a complaint to the consensus cluster. Upon receiving enough independent complaints, the system readjusts the shard by replacing the primary.

Communication in Arma follows several distinct patterns. Individual transactions flow from clients to routers and then to batchers (purple paths in Figure~\ref{fig:arma-arch}). Full batches are replicated among batchers within the same shard and subsequently forwarded to assemblers (green paths in Figure~\ref{fig:arma-arch}). Assemblers stream finalized blocks to committers (black paths in Figure~\ref{fig:arma-arch}). Compact digest messages (BAFs) are sent from batchers to the consensus layer, replicated across it, and later consumed by assemblers as BAs (blue paths in Figure~\ref{fig:arma-arch}). Finally, control messages between batchers and the consensus layer form the system's control plane (red paths in Figure~\ref{fig:arma-arch}).

\section{Components and Protocols}
\label{sec:protocols}

In this section we present in detail the four components that Arma is composed of. We present the sub-protocols that collectively give Arma its BFT properties. Additionally, we describe the reconfiguration flow and its challenges.

\subsection{Routing and Validation}
\label{sec:router}
In Arma, a correct client sends its transaction to all parties.
More specifically, the transaction is submitted to the routers of each party.
A router node is the simplest component among the four, operating in
a stateless manner with two roles: (1) mapping transactions to shards and forwarding them to the corresponding batcher nodes of one's party.
(2) performing validity checks on the transaction and dropping it if it is found invalid.

\textbf{Mapping Transactions to Shards.}
To ensure censorship resistance and de-duplication, it is essential that transactions are mapped to shards in a deterministic manner.
In this way, assuming a client follows the protocol, and submits the transaction to all parties, all correct parties' routers would forward the received transactions to the appropriate batchers, ensuring that all correct batchers of the shard will receive the transaction.
Additionally, for effective load balancing across the shards, the router must distribute the transactions among the known $k$ shards in a manner that is as close to a uniform distribution across the set $\{1,\dots,k\}$ as possible.

The mapping function used in Arma is a CRC64-based hash, applied to the transaction's payload bytes.
The resulting hash value is then reduced modulo $k$ to determine the shard assignment.
While a cryptographic hash function could serve as a suitable choice, it is worth noting that the router does not require collision resistance and one-way properties for shard mapping. Instead, the lightweight CRC64 checksum is sufficient and provides better performance, making it more suitable for the high-throughput and low-latency requirements of transaction routing.
As a side-effect, this mapping also produces a request identifier that can be used to track transactions across the system.

\textbf{Transaction Verification and Classification.}
Besides forwarding transactions to their corresponding shards, routers ensure that transactions are well-formed and properly signed by the submitting clients. These signatures are used to verify that the client's identity is authorized to submit transactions to the system. In contrast, endorsing client/peer signatures are contained within the transaction payload and are verified later by the scalable committer (peer), rather than by the orderer.

In earlier protocols such as \cite{Androulaki2018} and \cite{Mir-BFT}, a single ordering node per organization is responsible for verifying all transactions arriving from clients, in addition to ordering and committing them to the block ledger. In Arma, verification is largely delegated to routers, enabling dedicated compute resources to be allocated to this task. Moreover, the router workload is inherently embarrassingly parallel, allowing both scale-up and scale-out: routers can scale up by leveraging more powerful machines with additional CPUs, and scale out by deploying multiple routers that operate in parallel. As we demonstrate in Section~\ref{sec:eval}, routers can be scaled independently of other server roles.

The router performs multi-level verification on each incoming transaction:
\begin{enumerate}
	\item \textit{Signature and Policy Verification}: Each request is verified to have valid signatures and comply with channel policies. This is a form of access control.
	\item \textit{Structure Verification}: The router validates the request structure and classifies the request type (e.g., regular transaction, configuration update).
	\item \textit{Type Classification}: The router distinguishes between two classes of requests: regular transactions are forwarded to their assigned batcher nodes, while configuration update transactions are forwarded to the consenter node in the router's party, since configuration updates are validated and ordered by the consensus nodes rather than batched (see Section~\ref{sec:reconfig}). Invalid or unsupported request types are rejected.
\end{enumerate}

Signature verification is compute intensive. In Arma we include the option to configure a weaker form of access control, by permitting session-based authorization via mutual-TLS. With this option, submitting client signatures are not verified. For some applications this is good enough, and saves compute resources. Note that the submitting client signature is a stricter form of access control: it also binds the TxID produced by the submitter (from its identity and a nonce) to the transaction. Whether a transaction is valid is decided by the committer, based on the endorsing signatures and the endorsement policy, which the ordering service never evaluates. 

\subsection{Batching}
\label{sec:batching}

Every shard consists of a set of $|P|$ batchers, one from each party in the system. This cohort operates under a primary-secondary model in which one batcher serves as the \emph{primary}, and the remaining batchers serve as \emph{secondaries}. The primary is responsible for bundling received transactions into batches. A primary batcher is replaced and a new one is elected if it either (1) fails to include transactions from correct clients in its batches, (2) inserts bogus transactions into the batches, or (3) equivocates -- sending different batches to different secondaries on the same sequence (see below). The period during which a batcher serves as the primary is referred to as a \emph{term}. A term begins when the batcher is elected and ends when it is replaced. We now present the five core batcher operations: \emph{transaction dissemination}, \emph{batch attestation}, \emph{batch verification}, \emph{primary batcher rotation} and \emph{pending BAFs handling.}

\begin{figure}[ht]
	\centering
	  \includegraphics*[width=1.0\columnwidth]{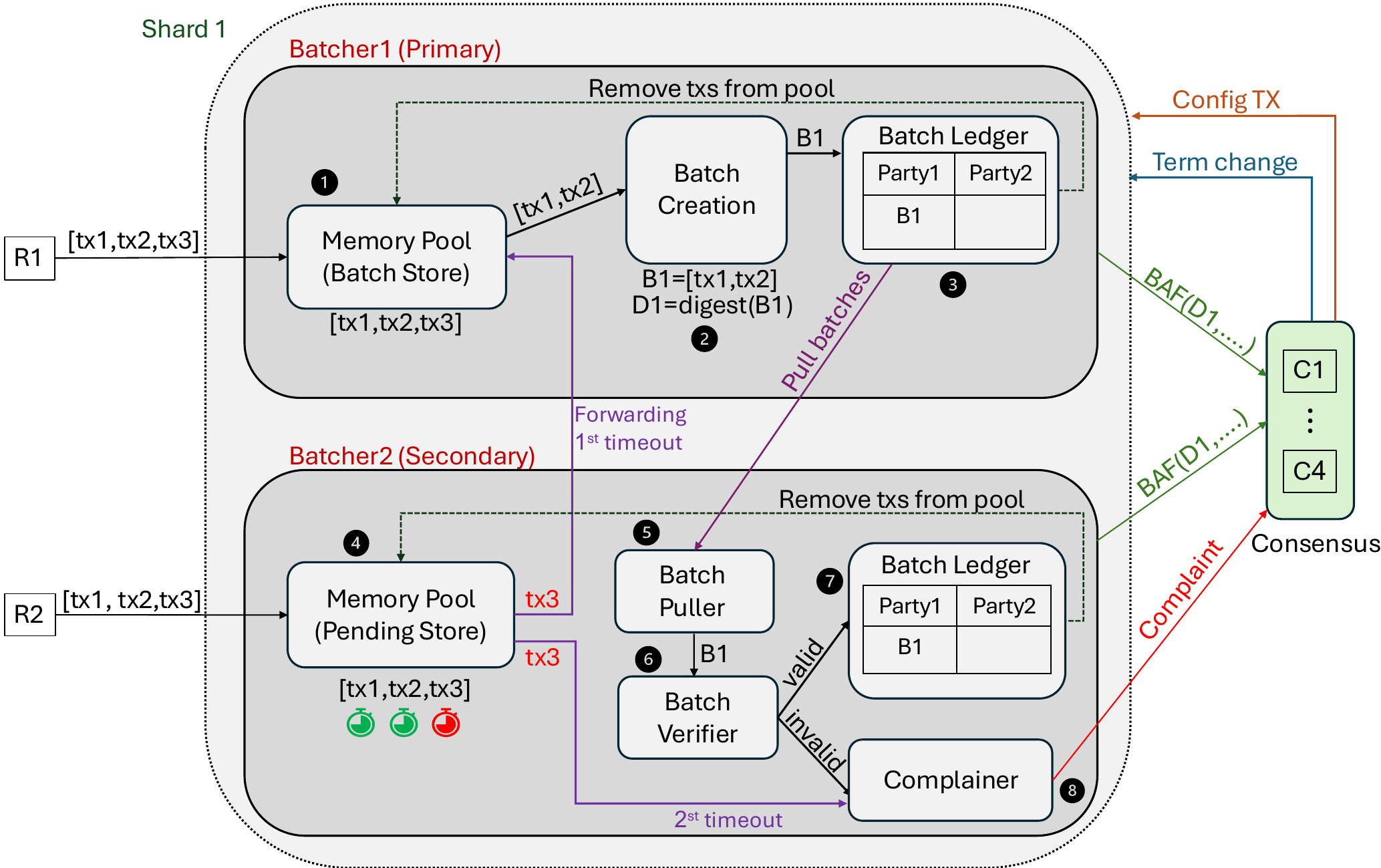}
	\caption{
      The batcher architecture.
      }
	\label{fig:arma-batcher}
    \Description{The batcher architecture}
\end{figure}

\textbf{Transaction Dissemination.}
Each router maps an incoming transaction to its corresponding shard and forwards it to the batcher assigned to that shard and managed by the same party as the router. 
If the designated batcher acts as a \emph{primary} node, it inserts the transaction into its memory pool (Figure~\ref{fig:arma-batcher}~\ding{202}), periodically selects a set of transactions to form a batch (Figure~\ref{fig:arma-batcher}~\ding{203}), and persists the generated batches to disk (Figure~\ref{fig:arma-batcher}~\ding{204}) accompanied by the primary's signature over the batch. The primary batcher algorithm is described in Algorithm~\ref{alg:primbatcher}.
If the designated batcher acts as a \emph{secondary} node, it inserts the transaction into its memory pool (Figure~\ref{fig:arma-batcher}~\ding{205}). %

Secondary batchers replicate all batches persisted by the primary using a reliable broadcast protocol, which differs from Byzantine atomic broadcast protocols such as the one described in \cite{NarwhaleAndTusk}.
When a secondary batcher receives a batch from the primary (Figure~\ref{fig:arma-batcher}~\ding{206}), it validates it (Figure~\ref{fig:arma-batcher}~\ding{207}), persists it to disk (Figure~\ref{fig:arma-batcher}~\ding{208}), and removes the corresponding transactions from its memory pool.
The secondary batcher algorithm is depicted in Algorithm~\ref{alg:secbatcher}.

If a valid transaction remains in a correct secondary batcher's memory pool without being included in any batch generated by the primary for a period of time, the secondary forwards the transaction directly to the primary batcher.
This guarantees that the primary will eventually receive the transaction.
If the primary still does not include the transaction in any future batch, then a correct secondary can safely conclude that the primary is misbehaving (censoring the transaction), and send a complaint vote against it to the consensus nodes (Figure~\ref{fig:arma-batcher}~\ding{209}).

Note that both primary and secondary batchers maintain a local memory pool for incoming requests. The primary uses this pool as a batch store from which batches are constructed, whereas the secondary uses it as a pending store retaining transactions until they appear in a valid batch from the primary. The secondary also monitors transaction timeouts within the pool, applying both an initial forwarding threshold (first timeout) and a second timeout, beyond which, if the transaction remains unbatched, a complaint is issued against the primary.

\textbf{Batch Attestation.}
A batch is uniquely identified by the tuple $\langle \mathtt{shard,primary,seq,digest} \rangle$,
where $\mathtt{shard}$ and $\mathtt{primary}$ specify the batcher that created the batch, $\mathtt{seq}$ is a sequence number of consecutive integers generated by said primary, and $\mathtt{digest}$ is a secure cryptographic hash of the batch (SHA-256 on a cryptographically secure serialization, to protect against a second pre-image attack).
After a batch $B$ has been persisted to disk, any correct batcher $X$, be it primary or secondary, creates a \emph{batch attestation fragment} (BAF) by signing the unique batch identifier $\langle \mathtt{shard,primary,seq,digest} \rangle$. 
The BAF also includes the primary's signature over the batch.
The generated BAF is then submitted to all consensus nodes, attesting that the corresponding batch has been successfully persisted at $X$. Since a BAF is signed by both primary and secondary, (1) a primary attempting to equivocate by sending two different batches with the same $\langle \mathtt{shard,primary,seq} \rangle$ to different secondaries would be detected by the consensus replicated state machine (RSM, see Section~\ref{sec:consensus}); and (2) a secondary cannot send a BAF over a batch that was not created by a primary without being detected by the consensus RSM. 

\textbf{Batch \& Transaction Verification.}
Transactions (TXs) can arrive at the batchers through three different paths. First, from the router of the same party, those TXs are verified at the router. Second, a secondary receives batches of TXs from the primary. Third, a primary may receive TXs forwarded by secondary batchers.
When a TX is received from outside the party, it needs to be verified to prevent injection of invalid or malformed TXs.
This can be done by having the secondary batchers verify all of the TXs contained in the incoming batches, and primaries verify forwarded TXs from secondaries. 
As part of the batch verification process, a secondary batcher first ensures that the batch is not empty, signed properly by the primary, complies with protocol-defined constraints on transaction count and size, and contains the expected shard, primary and sequence. It then verifies each transaction in the batch, and the costly part of verification is verifying the clients' signatures over the TXs.

However, an optimization is available. A secondary may inspect each transaction in an incoming batch, and first check whether it is already present in its memory pool. If it is, said TX has been verified by the router operated by the same party and therefore does not need to be verified again. The same can be applied by the primary when handling incoming forwarded TXs from secondaries. In both cases, when verification is required, it is the same set of checks done by a router when it processes incoming TXs. This means that in the normal case where all parties and clients are behaving correctly, TX signature verification is performed only by the routers, leaving the batcher with a lean verification process. 

When a correct secondary detects an invalid batch received from a primary, it submits a complaint vote against the primary to the consensus nodes.
If enough secondaries complain, the primary will be deposed and a new primary will be elected. For this reason, the primary needs to verify every TX forwarded to it; otherwise, a faulty secondary may corrupt a primary with a bogus TX.

\textbf{Primary Rotation.}
\label{sec:batch-rotation}
Batchers utilize the BFT consensus RSM as a bulletin board that tracks, for
each shard, complaint votes against a given primary. When a correct secondary batcher observes misbehavior from the primary, it sends a complaint vote to the consensus nodes for ordering and broadcast. The complaint may report two types of primary misbehavior: (1) disseminating invalid batches, or (2) censoring transactions from correct clients.
A complaint vote from a batcher consists of its signature on the identifiers of the shard and the current term, which translates directly to the identity of the primary.

A primary change is initiated if $f+1$ distinct batchers of a shard successfully submit complaint votes against the current primary. Upon reaching this threshold, the term is incremented by $1$ and a new primary batcher is selected. A deterministic function (round robin) maps the term to a batcher identity.
By defining the threshold to be $f+1$, Arma ensures that (1) no coalition of $f$ faulty parties (i.e., batchers) can overthrow a correct primary, and (2) a faulty primary will be overthrown only if at least $1$ correct party detects its misbehavior.

The consensus RSM also tracks attempts of primary equivocation, and if detected, immediately initiates a term change.

\textbf{Pending BAFs Handling.}
When a term change or a configuration update occurs, there might be batches that were attested by some batchers, but for which the consensus did not collect the threshold of at least $f+1$ BAFs required to form a BA. To ensure that the transactions in such batches are not lost, the batcher resubmits them to the memory pool, by tracking these \emph{pending BAFs} in the consensus state immediately after a term change or config update event (see Section~\ref{sec:consensus}).

\RestyleAlgo{algoruled}
\begin{algorithm}[]
    \While{Batcher $p$ is primary}{
        $B.data \leftarrow \mathcal{M}.GetTxs()$\;
        $B.batchId \leftarrow \langle shard, primary, seq, Digest(B.data) \rangle $\;
        $B.\sigma \leftarrow sign_p(B.batchId)$\;
        $\mathcal{L}.Append(B)$\;
        
        Secondaries.Broadcast( $B$ )\;

        BAF $\leftarrow \langle B.batchId , B.\sigma, \varnothing \rangle$\;
        Consensus.Broadcast( BAF )\;
        $\mathcal{M}.Remove(B.data)$\;
        $seq \leftarrow  seq + 1$\;
    }
    \caption{Primary batcher algorithm.\\ A batch $B$ is proposed by the primary. The primary persists the batch in its ledger $\mathcal{L}$, and sends it to all secondary batchers. Then, the primary sends a BAF, consisting of the batchID and the signature, to the consensus. Finally, the transactions in $B$ are removed from the memory pool $\mathcal{M}$.}
    \label{alg:primbatcher}
\end{algorithm}

\begin{algorithm}[]
    \While{Batcher $q$ is secondary}{
        $ B \leftarrow$ Primary.Receive()\;
        \uIf{ !valid($B.data$) or !valid($B.\sigma$) or $B.batchId.seq \ne expectedSeq$ }{
            Consensus.Broadcast( Complaint($primary$) )\;
        } 
        \Else{
            $\mathcal{L}.Append(B)$\;
            BAF $\leftarrow \langle B.batchId , B.\sigma, sign_q(B.batchId) \rangle$\;
            Consensus.Broadcast( BAF )\;
            $\mathcal{M}.Remove(B.data)$\;
            $expectedSeq \leftarrow  expectedSeq + 1$\;
        }
    }
    \caption{Secondary batcher algorithm. \\ A batch $B$ is pulled from the primary batcher. The secondary batcher validates it and sends a complaint if validation fails. Then, it persists the batch, prepares a BAF, which consists of the batchID, the primary's signature, and its own signature, and sends it to consensus. Finally, the secondary batcher removes the transactions in $B$ from its memory pool.}
    \label{alg:secbatcher}
\end{algorithm}

\subsection{Consensus}
\label{sec:consensus}

\begin{figure}[ht]
	\centering
	  \includegraphics*[width=1.0\columnwidth]{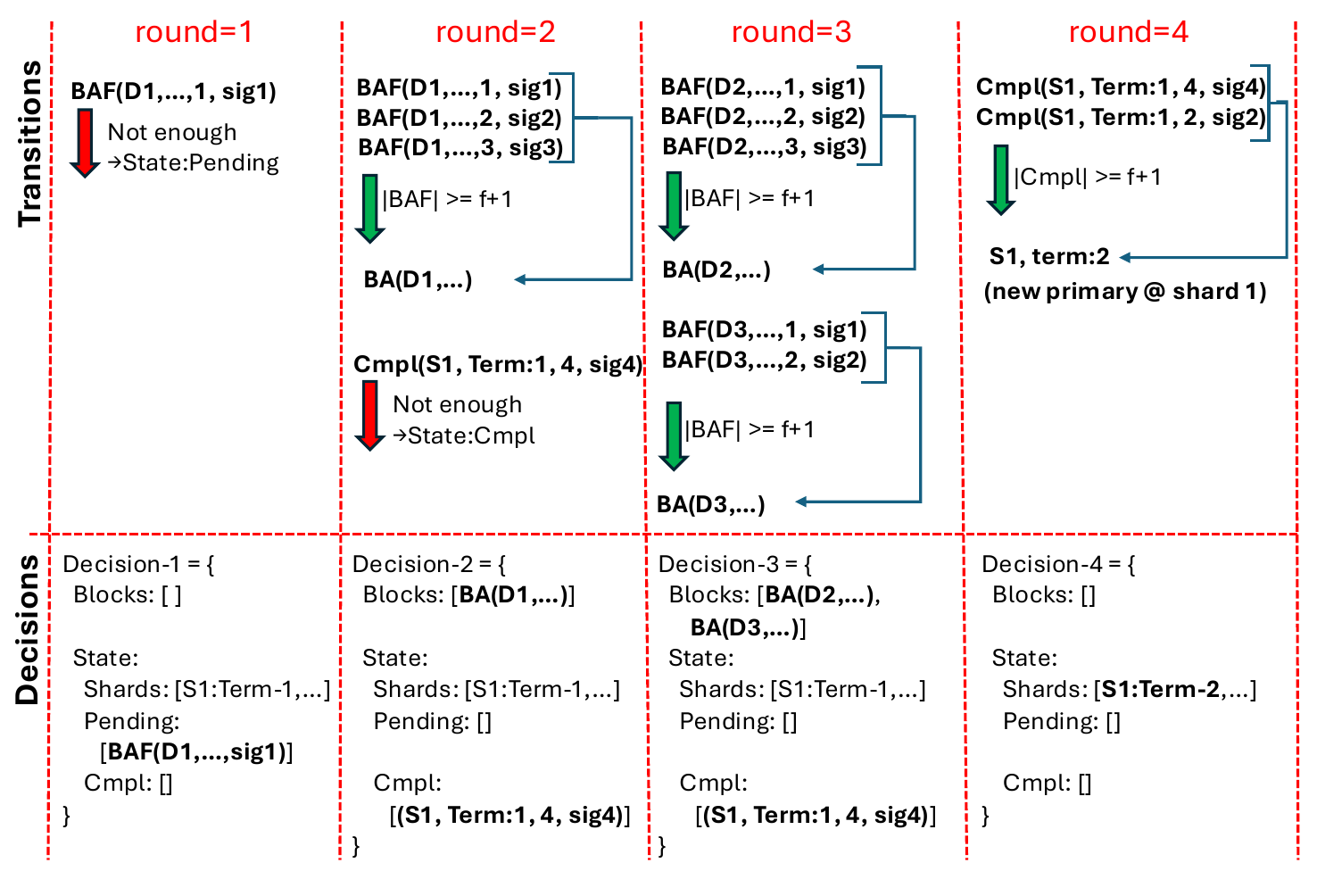}
	\caption{
      Example: the consensus state machine ($f=1$). In round 1: a BAF is submitted by batcher 1; as the number of BAFs on digest D1 does not cross the threshold ($f+1=2$), it is stored in State:Pending. In round 2: two more BAFs on D1 are submitted, thus crossing the threshold, and compiled into a BA; a complaint from batcher 4 is submitted and stored in State:Cmpl. Round 3: multiple BAFs on two different digests (D2,D3) are collected and two BAs are created in the same decision. Round 4: another complaint on shard 1 arrives, crossing the threshold, thus triggering a term change and primary rotation in shard 1.
      }
	\label{fig:arma-consenter-trans}
\end{figure}

Once a batcher has persisted a batch, it is ready to be ordered by the consensus protocol. 
The batcher then sends a BAF to all consensus nodes, which then totally order the BAFs by running a BFT consensus protocol. 

The consensus nodes execute a BFT consensus protocol in rounds. 
In each round, a \emph{decision}, signed by the consensus nodes, is created.
A decision contains a \emph{chain of blocks}, each block pointing to the previous one, and the current consensus \emph{state}. 
Each block's header contains a sequence number of consecutive integers, a hash pointer to the previous block, and the data hash --- which is a digest of the corresponding batch.  
Each block is signed by a quorum of consensus nodes and the signatures reside in the block's metadata.
Loosely speaking, a quorum is $2f+1$ nodes when the number of parties is $n=3f+1$.
The block metadata also includes the shard-ID, primary-ID, and batch sequence of the respective batch. This allows the assembler to extract the $BatchID$ from the block (see Section~\ref{sec:assembly}).
The data in such blocks is missing, and is later filled in by the assembler nodes once the corresponding batches have been retrieved. These blocks are also referred to as \emph{Batch Attestations (BAs)}.
Additionally, each decision contains the current consensus state. 
The state contains the current term in each shard, pending BAFs and complaints, which will be explained in the following subsections.

\textbf{Collecting BAFs and Creating Blocks.}
The criterion for the inclusion of a batch in the total order is set to collecting a threshold of $f+1$ BAFs for that batch.
This threshold suffices because once $f+1$ distinct BAFs for the same batch are ordered, this batch can be retrieved from at least one non-faulty party (batcher).
When that threshold is met, the consensus will create a block corresponding to that batch, sign it, collect more signatures and add it to the next decision.
A decision can contain more than one block (see an example in Figure~\ref{fig:arma-consenter-trans}), which improves the efficiency of the ordering process.

\textbf{BAFs aggregation in different BFT rounds.}
During the process of totally ordering BAFs, a very likely scenario is one where $f+1$ BAFs of the same batch are totally ordered, but in different BFT rounds.
To not lose the BAFs that are ordered in previous rounds, Arma maintains a list of pending BAFs. 
In each round, pending BAFs from the previous round are aggregated with the BAFs ordered in the current round, and the BAFs are grouped by batch to find the batches that reach the threshold.
Then, the leftover BAFs for which a threshold was not found are passed as pending BAFs to the next round. 
This ensures deterministic processing of BAFs and consistent block signing.
We depict this process in Algorithm~\ref{alg:consensus:BAFsAggregation}. However, this procedure has a minor flaw: after $f+1$ distinct BAFs for some batch are accumulated, 
they are purged, but additional BAFs (of the same batch) may then accumulate in future rounds. 
This is because more than $f+1$ batcher nodes may submit their BAFs, but there is no guarantee that they end up being proposed in the same BFT round. 
Two scenarios can then occur. 
The first is when $f+1$ BAFs for that same batch are collected in the following rounds, leading to the creation of two blocks with the same batch digest.
The second is when additional BAFs are collected for the same batch, but not enough to create another block, leading to the accumulation of \emph{orphaned} BAFs in the pending list.
The solution we propose is holding a database for digests of batches for which enough BAFs were collected. Thus, future BAFs for such batches can be easily identified and discarded, as can be seen in Algorithm~\ref{alg:consensus:BAFsAggregation}.

\RestyleAlgo{algoruled}
\begin{algorithm}[]
			$T \leftarrow \emptyset$ \tcp*{map: key $k$ $\rightarrow$ set of BAFs of same batch}

			\ForEach{$\textnormal{BAF} $ $b \in P_i \cup N_i$}{
				$k \leftarrow \langle b.\mathtt{shard}, b.\mathtt{primary}, b.\mathtt{seq}, b.\mathtt{digest} \rangle$\;
                \If{$b.\mathtt{digest} \notin D $}{
				$T[k] \leftarrow T[k] \cup \{b\}$\;
                }
			}

			$P_{i+1}, B_i  \leftarrow \emptyset$\;
			\ForEach{$k$ in keys($T$)}{
				\uIf{$|T[k]| \ge f+1$}{
					$B_i \leftarrow B_i \cup T[k]$\;
                    $D \leftarrow D \cup k.digest$\;
				}\Else{
					$P_{i+1} \leftarrow P_{i+1} \cup T[k]$\;
				}
			}

			\KwRet{$P_{i+1}, B_i$}

			\caption{Per-round processing (a round produces one consensus decision, see Section~\ref{sec:consensus}): 
            given pending BAFs $P_i$ and new BAFs $N_i$ for round $i$,  
            return $P_{i+1}$ - pending BAFs carried to round $i+1$; and $B_i$ - BAFs of batches that meet the threshold.
            The database $D$ stores digests of batches for which enough BAFs were collected.}
			\label{alg:consensus:BAFsAggregation}
\end{algorithm}

\textbf{Ordering Complaints and Term Change.}
A secondary batcher that suspects primary misbehavior submits a complaint vote to the consensus nodes.
These nodes order the received votes, which are incorporated into the \emph{state} as part of subsequent decisions. Once the ordered complaints against the same primary (within the same shard) reach the threshold of $f+1$ distinct batchers, the consensus nodes trigger a term change (i.e., primary rotation for that shard) by updating the term in the state (see Figure~\ref{fig:arma-consenter-trans}).
Batchers continuously consume the state from the consensus nodes and track the current term.
Upon observing a term change for its shard, a correct batcher designates a new primary or takes on the role of the primary.
The consensus RSM monitors the incoming and pending BAFs for possible equivocation or other forms of malicious behavior by the primary, and if detected, initiates a term change for the corresponding shard. Concretely, a term change for a shard is triggered by $f+1$ distinct complaints against its current primary, or by equivocation: BAFs that carry different digests for the same $\langle \mathtt{shard,primary,seq} \rangle$. 

\textbf{Configuration Transaction Ordering.}
A configuration update transaction is forwarded from the routers to the consensus nodes, as described in Section~\ref{sec:router}. 
The consensus then verifies the configuration proposal against predefined rules. Next, the new configuration is totally ordered, with the other BAFs and complaints.
The consensus nodes create a configuration block, and the block is placed as the last block in the chain of blocks in the next decision. More details can be found in Section~\ref{sec:reconfig}.

\subsection{Assembly}
\label{sec:assembly}

The assembler nodes retrieve a stream of decisions from the consensus cluster.
Each decision is signed by a quorum of consenters, which the assembler nodes verify (unless received from the consenter of their own party, which is trusted). Each decision may include zero or more blocks (BAs).
The assembler's collator unit processes the BAs in order, extracts from each BA the $BatchID$, and fetches the full batch from the batchers. 
It then sets the batch data into the (empty) block data field, and appends the full block to the ledger (see Algorithm~\ref{alg:assembler}). The challenge is to do this fast.

Fetching batches only on demand, when their corresponding BAs are received, can reduce throughput, as the assembler would have to wait for the batch to be fetched before it can proceed with block assembly. Therefore, we adopt a hybrid approach that combines both prefetching and on-demand fetching of batches. 

\textbf{Prefetching Batches.}
Prefetching is based on the observation that under normal conditions batches are steadily created by primaries with consecutive sequence numbers, and that the intra-shard broadcast is reliable. 
The assembler's prefetcher unit requests from each batcher of its party (one per shard) a stream of all the batches that batcher receives from any primary (i.e., a stream per potential primary). Under normal conditions the assembler receives one active stream from each shard, that carries the batches that the current shard primary had created. 
The fetched batches are stored in an index that supports efficient insertion and retrieval by $BatchID$. The index is a large in-memory cache that implements eviction policies to manage memory usage. Normally, a batch is already in the index when the respective BA is processed.

\textbf{On-Demand Fetching of Batches.}
If the batch is not available in the index, then after a timeout, the assembler will explicitly request the batch from all batchers in the corresponding shard.
This provides a fallback mechanism to ensure that the block assembly process can proceed when the prefetching process has not yet fetched the required batch, or when the batch is not available in the batcher of the assembler's party. This is rare, but can happen, since a BA only guarantees that the batch is present in \textit{at least one correct batcher} in a shard, not necessarily at every batcher.

This approach allows the assembler to balance the trade-offs between latency and resource utilization, while ensuring that blocks can be assembled efficiently even in the face of unpredictable batch availability.

\RestyleAlgo{algoruled}
\begin{algorithm}[]
			\SetKwBlock{DoParallel}{do in parallel}{end}
			\DoParallel{
				\tcp{Prefetcher: pull batches from batchers and index them}
				\ForEach{incoming batch $B$ from batchers}{
					$\mathcal{I}.Put(B)$\;
				}

					\tcp{Collator: consume ordered batch attestation, retrieve or fetch batches on demand, and append completed blocks}
				\ForEach{incoming batch attestation $ba$ from consenter}{
					\uIf{$\mathcal{I}.Exists(ba.BatchID)$}{
						$B \leftarrow \mathcal{I}.Pop(ba.BatchID)$\;
					}\Else{
						$B \leftarrow GetBatch(ba.BatchID)$\; 
					}

					$\mathcal{L}.Append(\langle ba, B\rangle)$\; \label{alg:assembler:line:append}
				}
			}

			\caption{Assembler workflow: the prefetcher continuously fetches batches and populates an index, while the collator processes ordered BAs, assembles blocks with batches retrieved from the index ($\mathcal{I}$) or fetched on demand, and appends completed blocks to the ledger ($\mathcal{L}$).}\label{alg:assembler}
\end{algorithm}

\subsection{System Reconfiguration}
\label{sec:reconfig}

\begin{figure}[ht]
	\centering
	  \includegraphics*[width=1.0\columnwidth]{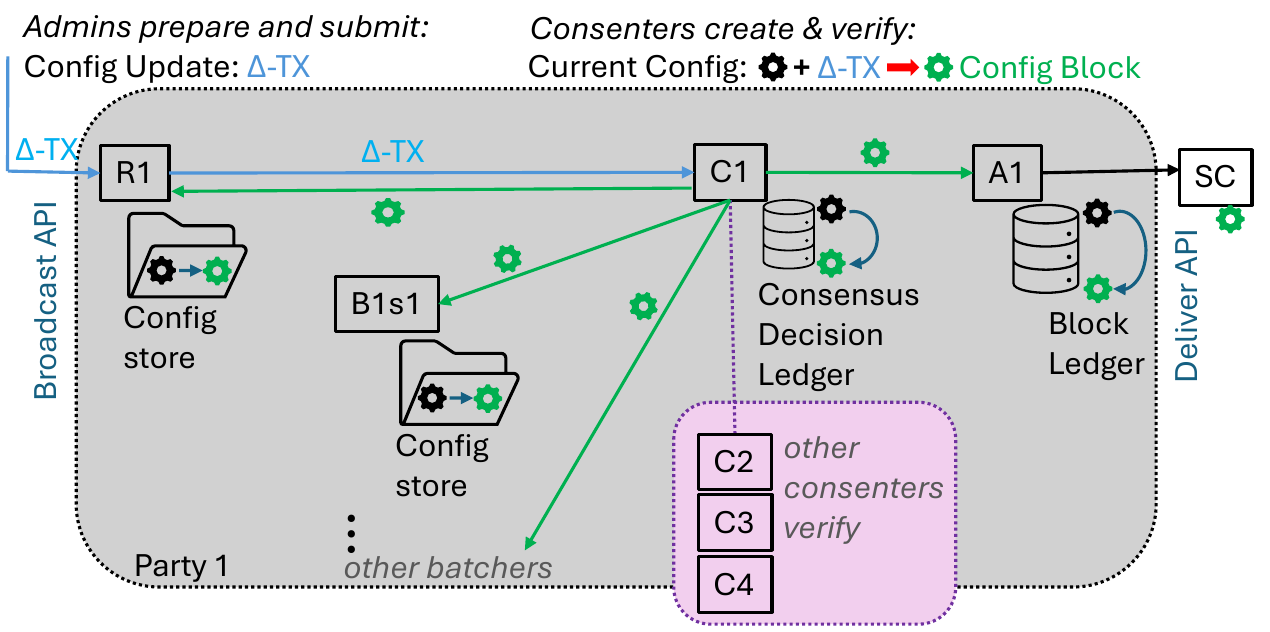}
	\caption{
      System reconfiguration flow.
      }
	\label{fig:arma-config}
\end{figure}

The Chaguar ordering service supports a dynamic reconfiguration process that allows changing shared configuration while allowing the system to continue and serve data TXs. This is an essential capability in a mission-critical BFT system, as we want to be able to remove a faulty (possibly malicious) party and replace it with a correct one with as little disruption to the business workload as possible. 

The configuration structure and config API of Chaguar follow the same principles as in Fabric. A config block includes a single config-TX, and is part of the blockchain. A network is started with a ``genesis'' block. To reconfigure (see Figure~\ref{fig:arma-config}), an admin calculates the difference between the current and new configuration and sends a config-update TX to the router via the Broadcast API. The config update is validated first by the router, and is then sent directly to the consenter. The consenter validates it again, builds a config block and includes it as the last item in the blocks list in a decision. Consensus followers also verify the new config as part of the agreement protocol. Note that unlike BAs, the config block in the decision contains data --- the full new config.

As the decision is delivered, it is disseminated to the routers, batchers, and assemblers; those nodes follow the stream of decisions out of the consensus cluster and extract the config when it is available. Applying the config requires special attention: as it is disseminated on a different path than the data, existing TXs in the batchers' memory pool and in all batches that have not yet been finalized (included in a BA) must be re-validated. This must be done to preserve the predicate that a TX in the chain must be valid relative to the config block that precedes it. This principle is also reflected in the consensus state machine: upon receiving a config-TX in a round, it finalizes all the BAs it can, before inserting the new config block as the last item in the decision.

In order to preserve the safety and liveness of the system, verification does not only check the authority of admins, but also validates the internal consistency of the new config (e.g., validity of certificates), and transition rules relative to the current config (e.g., adding, removing or modifying one party at a time).

\section{Arma's BFT properties}
\label{sec:bft-prop}
In this section, we present the BFT properties that Arma satisfies. 
The two main properties are \emph{liveness} and \emph{safety}. 
The liveness property guarantees that if a correct client submits a transaction, then it will eventually be included in the ledger of all correct parties.
The safety property guarantees that the ledgers of correct parties never diverge.
These properties are formally stated in Theorems \ref{thm:liveness} and \ref{thm:safety}. Both theorems assume the partial-synchrony model~\cite{partial-synch-Dwork88} for the entire system, not only for the consensus cluster. The proofs assume a fixed configuration; extending them across reconfiguration (Section~\ref{sec:reconfig}) is not trivial, and we leave it to future work.

\begin{theorem}[Liveness Property]
    \label{thm:liveness}
    A transaction $\mathcal{T}$ submitted by a correct client will eventually be included in the ledger of all correct parties.
\end{theorem}

This theorem leads to the following corollary.
\begin{corollary}[Censorship Resistance]
    The Arma ordering protocol guarantees resistance to censorship of transactions by malicious nodes. 
\end{corollary}

\begin{theorem}[Safety Property]
    \label{thm:safety}
    For any two correct parties, the ledger of one is a prefix of the ledger of the other, and the ledgers of all correct parties eventually converge.
\end{theorem}

\subsection{Proofs of Arma's BFT properties}
We assume that a correct client submits each transaction to all parties. Furthermore, every correct party receives the transaction and returns a response to the client. Consequently, any transaction submitted by a correct client is guaranteed to reach at least $n - f \geq 2f + 1$ correct batchers in the corresponding shard.

First, we prove the following lemma, which shows that a malicious primary batcher cannot censor valid transactions.
\begin{lemma}[Resistance to Censorship of Transactions in Batches]
    \label{lem:censorship}
    If a transaction $\mathcal{T}$ is submitted by a correct client, 
    then eventually a primary batcher will include the transaction $\mathcal{T}$ in a batch $B$ and send it to at least $f+1$ correct batchers in the corresponding shard.
\end{lemma}

\begin{proof}[Proof of Lemma \ref{lem:censorship}]
    Let $\mathcal{P}$ be the primary batcher for the corresponding shard, when the transaction $\mathcal{T}$ is submitted. Let $\mathcal{B}_{\mathcal{T}}$ be the set of correct batchers in the shard that received the transaction $\mathcal{T}$. Recall that $|\mathcal{B}_{\mathcal{T}}| \geq 2f+1$.
    We consider the following cases.
    If $\mathcal{P}$ is correct and received $\mathcal{T}$, then it will include $\mathcal{T}$ in a batch $B$, and send it to all correct batchers.
    If $\mathcal{P}$ is correct but did not receive $\mathcal{T}$, then the batchers in $\mathcal{B}_{\mathcal{T}}$ would forward it to $\mathcal{P}$, and thus $\mathcal{P}$ should verify it and include it in a batch $B$, and then send $B$ to all correct batchers.
    Otherwise, we assume that $\mathcal{P}$ is Byzantine and may deviate from the protocol. We consider the following complementary cases.
    \begin{enumerate}
        \item If the primary never includes the transaction $\mathcal{T}$ in any batch sent to the batchers in $\mathcal{B}_{\mathcal{T}}$, then these batchers will eventually complain, and a term change will occur because $|\mathcal{B}_{\mathcal{T}}| > f+1$ and a threshold of $f+1$ complaints is achieved.
        \item Consider the complementary case. Let $i$ be the first sequence in which $\mathcal{P}$ included the transaction $\mathcal{T}$ in some batch $B_i$, and this batch was sent to one of the batchers in $\mathcal{B}_{\mathcal{T}}$. 
        First, note that if $\mathcal{P}$ sends different batches in the same sequence to different (correct) batchers, then the consensus will determine a term change, as described in Section~\ref{sec:consensus}. Additionally, if $\mathcal{P}$ sends $B_i$ to less than $f+1$ batchers from $\mathcal{B}_{\mathcal{T}}$ in sequence $i$, then at least $2f+1-f=f+1$ batchers will eventually complain as well. Otherwise, at least $f+1$ correct batchers will receive $B_i$.
    \end{enumerate}

    We conclude that either a batch that includes $\mathcal{T}$ was sent to $f+1$ correct batchers, or a term change has occurred. 
    In the latter case, we want to show that if a new primary is selected, still the above process can be repeated.
    Any batcher in $\mathcal{B}_{\mathcal{T}}$ that did not get a batch containing $\mathcal{T}$, still holds $\mathcal{T}$ in its memory pool, and expects the new primary to include $\mathcal{T}$ in a future batch.
    On the other hand, if a batcher in $\mathcal{B}_{\mathcal{T}}$ did get such a batch, and has already sent such a BAF before the term change, then $\mathcal{T}$ is no longer in its memory pool. As described in Section~\ref{sec:batching}, after a term change, the secondary batcher resubmits the transactions in the batch associated with this BAF, including $\mathcal{T}$, to the new primary and expects it to include it in a new batch. 
    Therefore, the above process will be repeated until a correct primary is selected, thus ensuring that $\mathcal{T}$ will eventually be included in a batch sent to $f+1$ correct batchers.
\end{proof}

\begin{lemma}[Submission of BAFs for Valid Transactions]
    \label{lem:bafs-submitted}
    If a transaction $\mathcal{T}$ is submitted by a correct client, then it will be included in a batch $B$, 
    for which at least $f+1$ BAFs will be submitted to the consensus cluster. 
\end{lemma}

\begin{proof}[Proof of Lemma 
\ref{lem:bafs-submitted}]
    As shown in Lemma~\ref{lem:censorship}, a primary batcher will include the transaction $\mathcal{T}$ in a batch $B$ and send it to at least $f+1$ correct batchers.
    We now consider the following two cases. First, if the batch $B$ is \emph{received} by at least $f+1$ correct batchers, then $f+1$ BAFs will be submitted to the consensus cluster.
    Secondly, it could be the case that the batch $B$ is received by less than $f+1$ correct batchers, due to a failure. 
    That is, the primary batcher could have crashed, and thus a term change will be triggered, and a new primary $\mathcal{P}'$ will be selected. Then, as we described in the proof of Lemma~\ref{lem:censorship}, after a term change batchers will forward transactions in batches of pending BAFs. And so the primary is now expected to propose a new batch that contains the transaction $\mathcal{T}$.
\end{proof}

We are now ready to prove Theorems  \ref{thm:liveness} and \ref{thm:safety}.
\begin{proof}[Proof of Theorem~\ref{thm:liveness}]
    As we have shown in Lemma~\ref{lem:bafs-submitted}, if a transaction $\mathcal{T}$ is submitted by a correct client, 
    then it will be included in a batch $B$, for which at least $f+1$ BAFs will be submitted to the consensus cluster.
    The consensus cluster is built on the SmartBFT library \cite{SmartBFT} and provides safety and liveness based on the partial-synchrony model~\cite{partial-synch-Dwork88}.
    Therefore, the consensus cluster will eventually order the corresponding BA for the batch $B$ that includes $\mathcal{T}$.
    Then, every correct assembler node will retrieve the corresponding BA from the consensus. Since $f+1$ BAFs were submitted for the batch $B$, at least one correct batcher is guaranteed to have the batch $B$ persisted in its storage.
    Hence the assembler node will be able to retrieve the batch $B$, and place its transactions, including $
    \mathcal{T}$, in the ledger.
\end{proof}

\begin{proof}[Proof of Theorem~\ref{thm:safety}]
    As we previously showed, the assembler's ledger in correct parties will hold all transactions that were submitted by correct clients. We first show that no bogus transactions are included in the ledger of correct parties, and then that all correct parties order the BAs identically.
    Recall that both the routers and batchers validate the transactions: the routers validate the transactions sent by the clients, 
    and the batchers validate the transactions bundled in the batches by a primary batcher, or forwarded by the secondary batchers. 
    Therefore, batches for which at least $f+1$ BAFs are submitted, will only include valid transactions, because at least one of the batchers that sent such BAF is correct. 
    As the consensus cluster provides safety as well, only BAs for valid batches will be ordered, and thus only valid transactions will be included in the assemblers' ledgers. Additionally, the consensus safety guarantees the same order of BAs in all correct consensus nodes, hence in correct assembler nodes, the order remains the same. Therefore, for any two correct assemblers, the ledger of one is a prefix of the ledger of the other; since every ordered BA is eventually assembled (proof of Theorem~\ref{thm:liveness}), their ledgers eventually converge.
\end{proof}

\section{Evaluation}
\label{sec:eval}
In this section, we evaluate the Arma ordering service. We first describe the experimental setup, then present the performance evaluation of Arma, and finally compare Arma with the Hyperledger Fabric BFT ordering service~\cite{Androulaki2018, SmartBFT}.

\begin{figure*}[t]
    \centering
    \begin{subfigure}[t]{0.32\textwidth}
        \centering
        \includegraphics[width=0.9\linewidth]{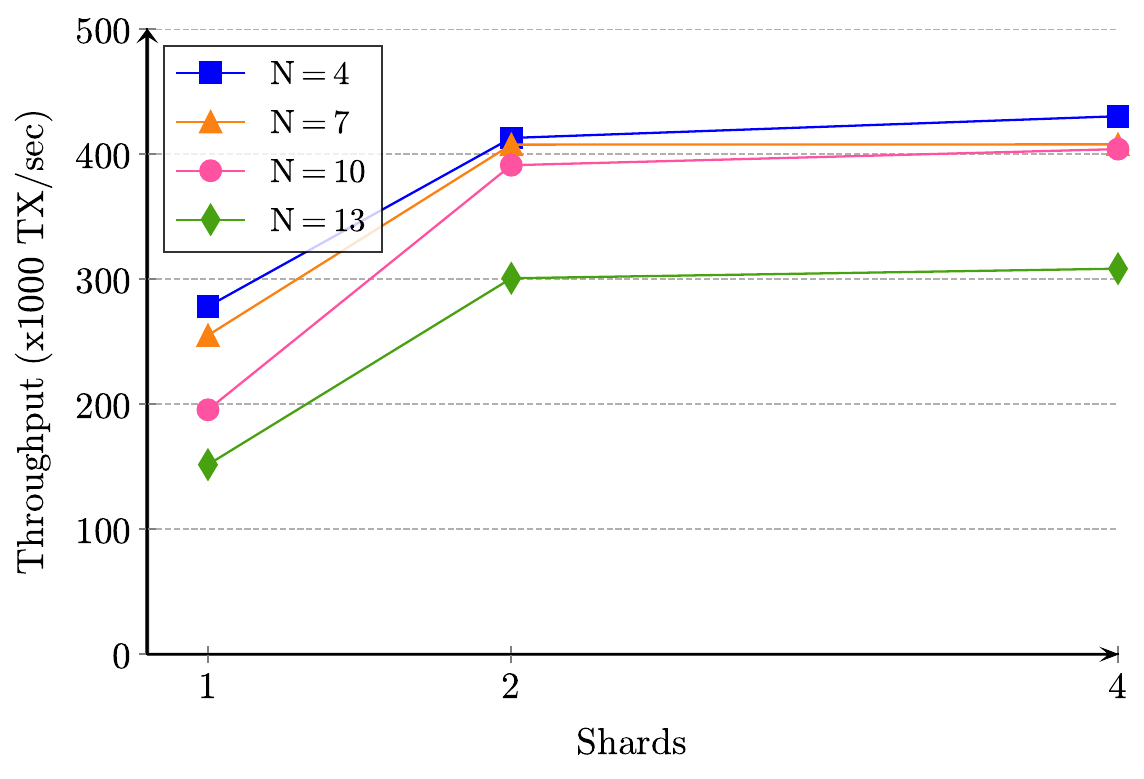}
        \caption{varying numbers of parties and shards -- $300$B TX size, single data center. (Reproduced from~\cite{fabricx_sigmod}.)}
        \label{fig:arma_sdc}
        \Description{Arma with varying numbers of parties and shards}
    \end{subfigure}
    \hfill
    \begin{subfigure}[t]{0.32\textwidth}
        \centering
        \includegraphics[width=0.9\linewidth]{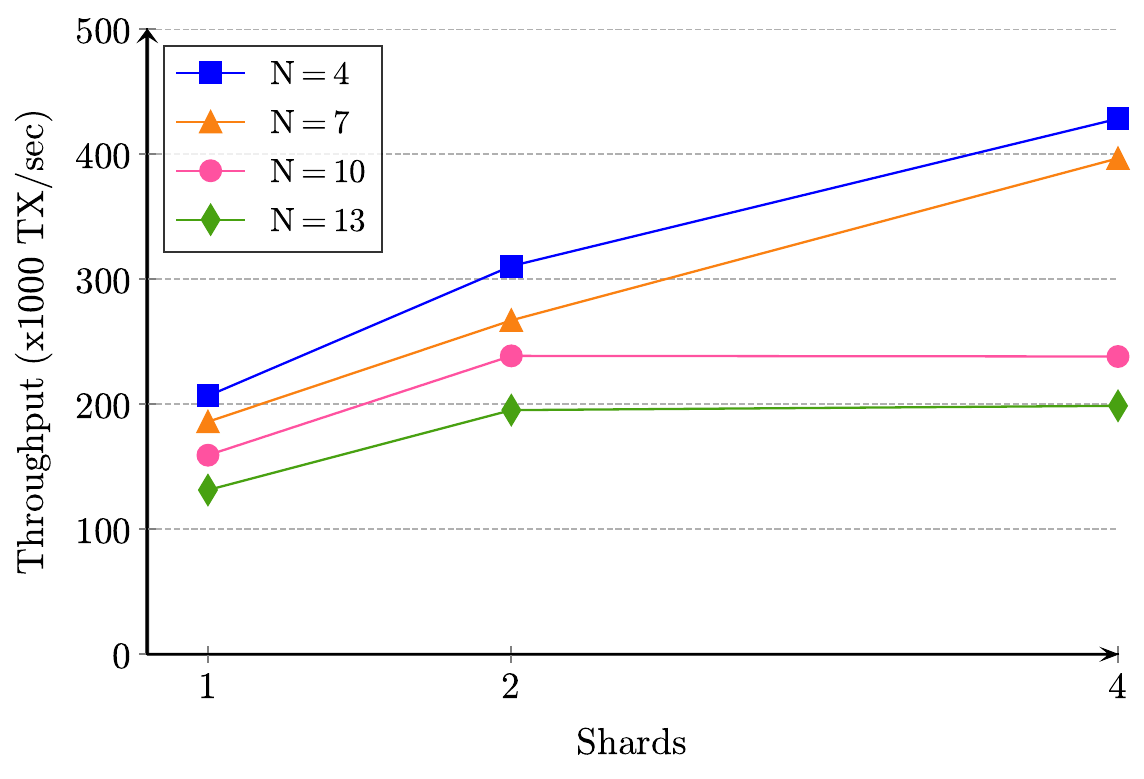}
        \caption{running on multiple data centers in a single continent -- $300$B TX size. (Reproduced from~\cite{fabricx_sigmod}.)}
        \label{fig:arma_mdc}
        \Description{Arma when running on multiple data centers in a single continent}
    \end{subfigure}
    \hfill
    \begin{subfigure}[t]{0.32\textwidth}
        \centering
        \includegraphics[width=0.9\linewidth]{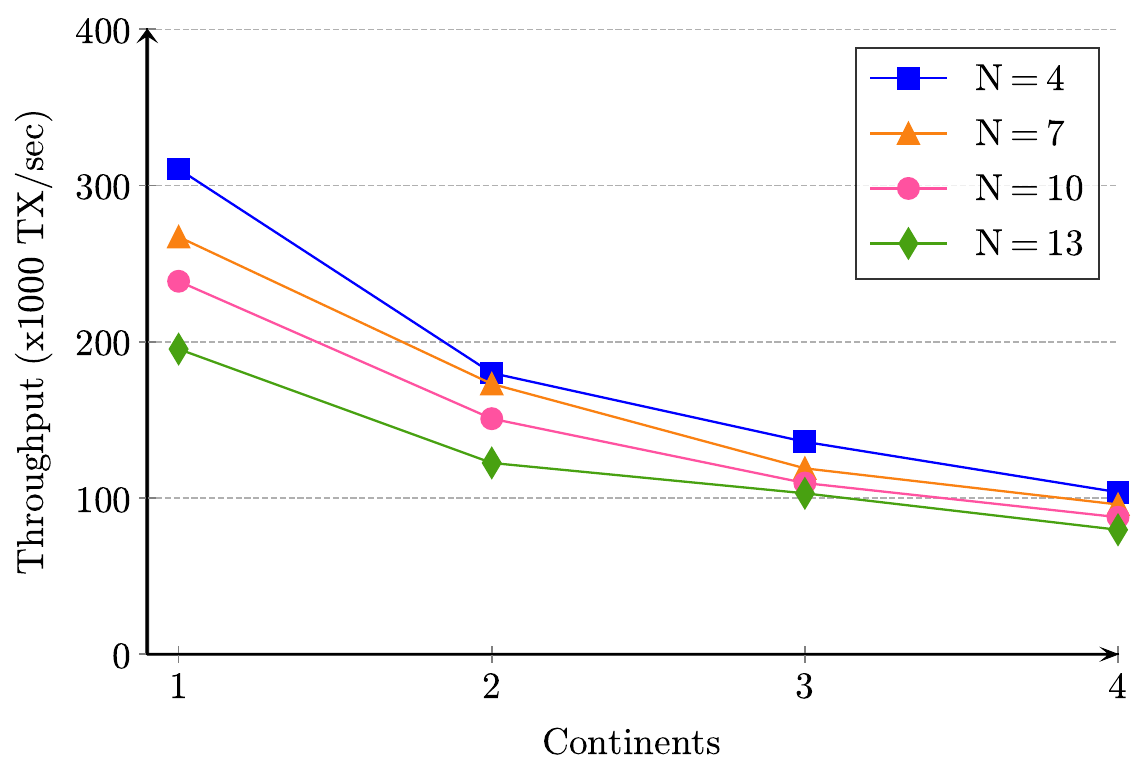}
        \caption{geo-distributed deployment -- 300B TX size, 2 shards.}
        \label{fig:arma_geo}
        \Description{Arma in a geo-distributed deployment}
    \end{subfigure}

    \caption{Arma's throughput under varying deployment scenarios.}
    \label{fig:arma_performance}
\end{figure*}

\subsection{Experimental Setup}
To evaluate Arma's performance, we deployed a custom workload generator on 4 machines located in the Ohio region, each machine hosting 10 clients executing in parallel. The clients submitted transactions to all parties (to the router nodes) in parallel, and ledger blocks were pulled from one of the parties (from the assembler node). We measured the system throughput and the end-to-end latency distribution of transactions. The experiments considered multiple transaction sizes, geographically distributed deployments spanning several data centers, and different system settings, to evaluate Arma under diverse conditions.

To isolate the impact of the architectural changes introduced by Arma on the monolithic ordering architecture of Hyperledger Fabric, most experiments excluded transaction signature verification and used session-based access control (mTLS). Additional experiments evaluated its impact on performance. The evaluation covers the normal path and crash failures; performance under active Byzantine attacks is out of scope, and BFT correctness is argued analytically in Section~\ref{sec:bft-prop}. Ablations that isolate each design choice are left to future work.

The ordering service components were deployed on AWS~\cite{aws-cloud} dedicated virtual machines (c5a instances) equipped with 32~vCPUs based on AMD EPYC 7002 series processors, 64~GiB of memory, running RHEL~10 and using EBS General Purpose (SSD) volumes supporting 3,000~IOPS and 125~MB/sec throughput. All experiments were deployed on AWS, except for the failure experiment in Figure~\ref{fig:experiment_arma_fail}, which was conducted on IBM Cloud~\cite{ibm-cloud}. This deployment has a lower peak capacity, which is why that experiment uses a lower load.

\subsection{Performance of Arma} \label{sec:arma-performance}
Figure~\ref{fig:arma_sdc} presents the throughput with varying numbers of parties and shards, maintaining an end-to-end latency of approximately 0.6 seconds and using 300-Byte transactions. Throughput increases with the number of shards; for example, for 4 parties, throughput increases from approximately 278,000 transactions per second (TPS) with a single shard to 430,000~TPS with 4 shards. In contrast, the throughput decreases as the number of parties increases, reaching 308,000~TPS with 13 parties and 4 shards.
Figure~\ref{fig:arma_mdc} further presents the throughput across multiple data centers located in Ohio, N.~Virginia, N.~California, and Oregon, while maintaining an end-to-end latency of approximately 0.8 seconds. The higher communication latency between sites reduces throughput, as expected.
In all experiments across multiple data centers, the nodes of each party were co-located within a single data center, whereas parties were distributed as evenly as possible across the participating data centers.

\textbf{Geo-distributed Deployments.}
We extend the evaluation to deployments spanning multiple continents. Figure~\ref{fig:arma_geo} presents the throughput with varying numbers of parties for deployments spanning one to four continents, using 300-Byte transactions and 2 shards.
Beginning with North America (Figure~\ref{fig:arma_mdc}), we incrementally extended the deployment across continents by adding Europe (Ireland and Frankfurt), then Asia (Tokyo and Singapore), and finally South America (S\~{a}o Paulo), for a total of four continents.
As the deployment expands across additional continents, system throughput naturally decreases due to the increased wide-area network latency.

\begin{figure*}[t]
    \centering
    \begin{subfigure}[t]{0.32\textwidth}
        \centering
    \includegraphics[width=0.9\columnwidth]{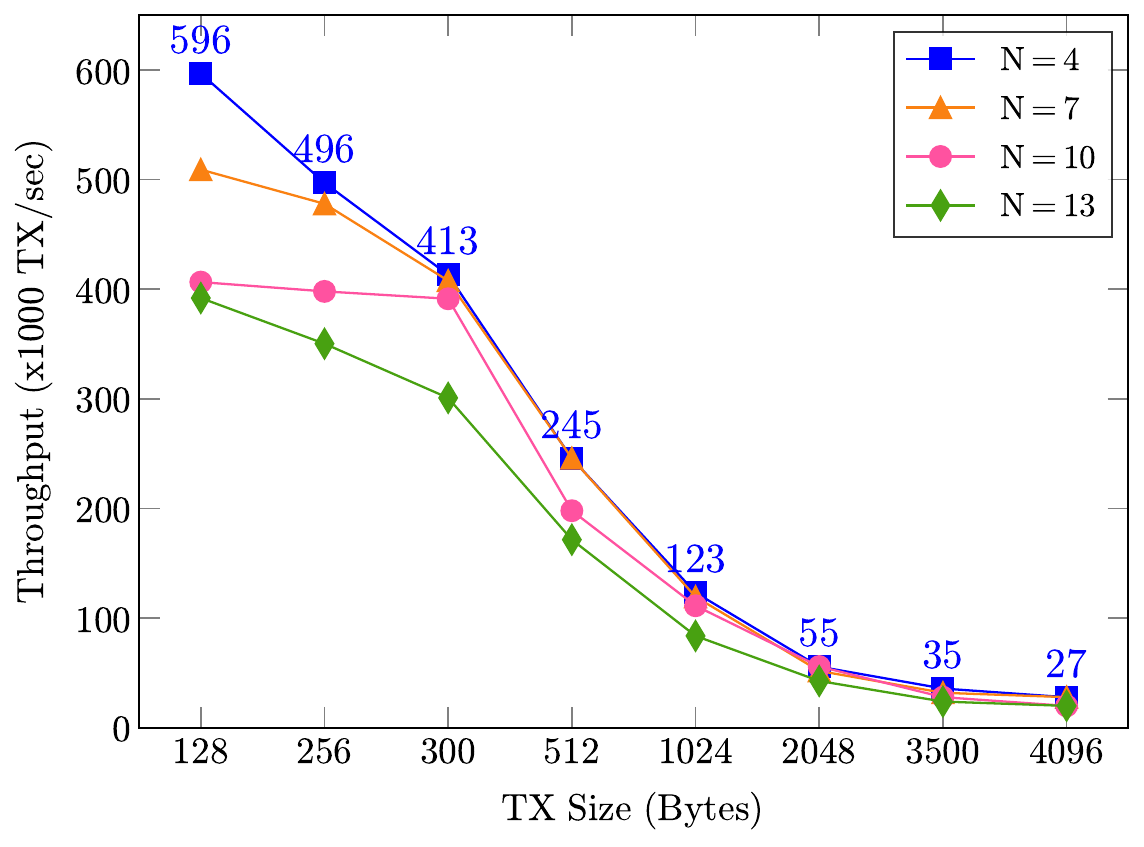}
        \caption{Arma throughput with varying transaction sizes -- 2 shards, \emph{single} data center. (Reproduced from~\cite{fabricx_sigmod}.)}
        \label{fig:experiment_arma_tx_size}
        \Description{Arma throughput with varying transaction sizes}
    \end{subfigure}
    \hfill
    \begin{subfigure}[t]{0.32\textwidth}
        \centering
    \includegraphics*[width=0.9\columnwidth]{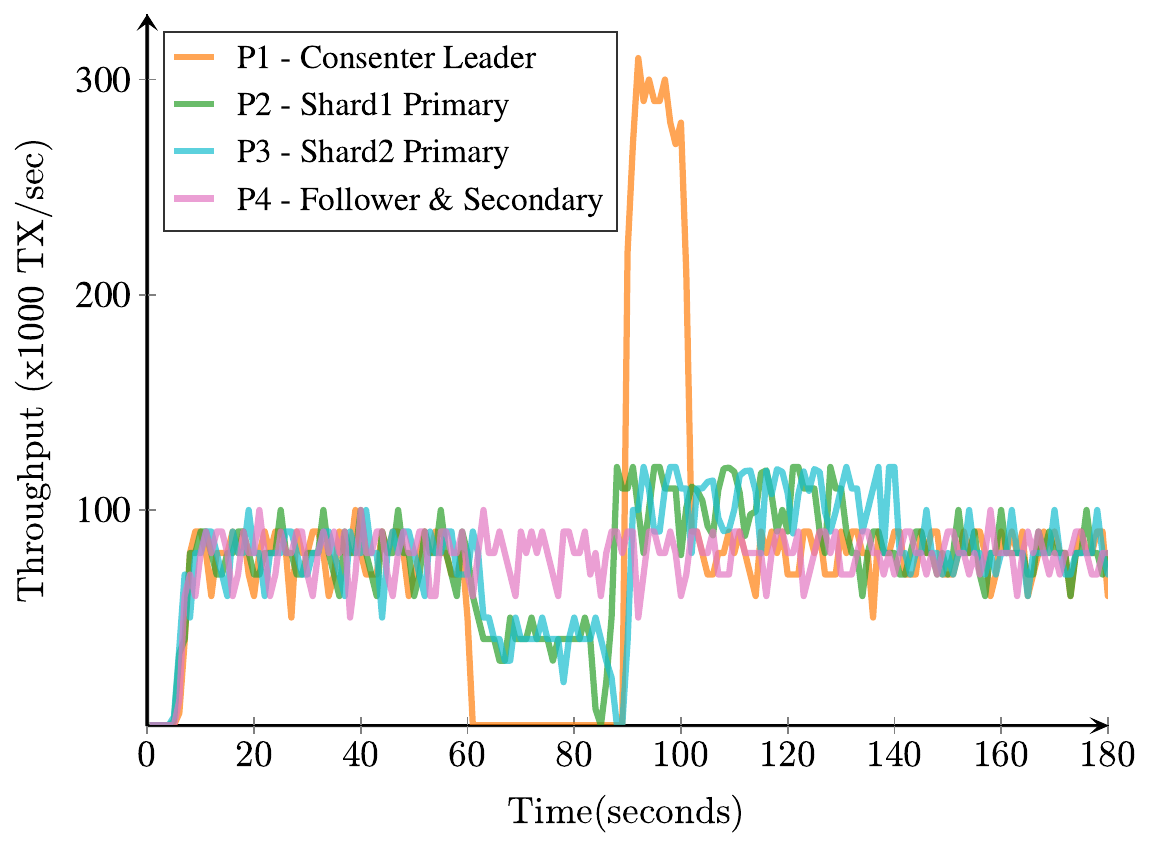}
    \caption{Arma throughput under party failures. Load: 80K TPS, 300B TX size; with: 4 parties, 2 shards. Party failure at t=60s. (Reproduced from~\cite{fabricx_sigmod}.)}
    \label{fig:experiment_arma_fail}
    \Description{Arma throughput under party failures}
    \end{subfigure}
    \hfill
    \begin{subfigure}[t]{0.32\textwidth}
        \centering
        \includegraphics*[width=0.9\columnwidth]{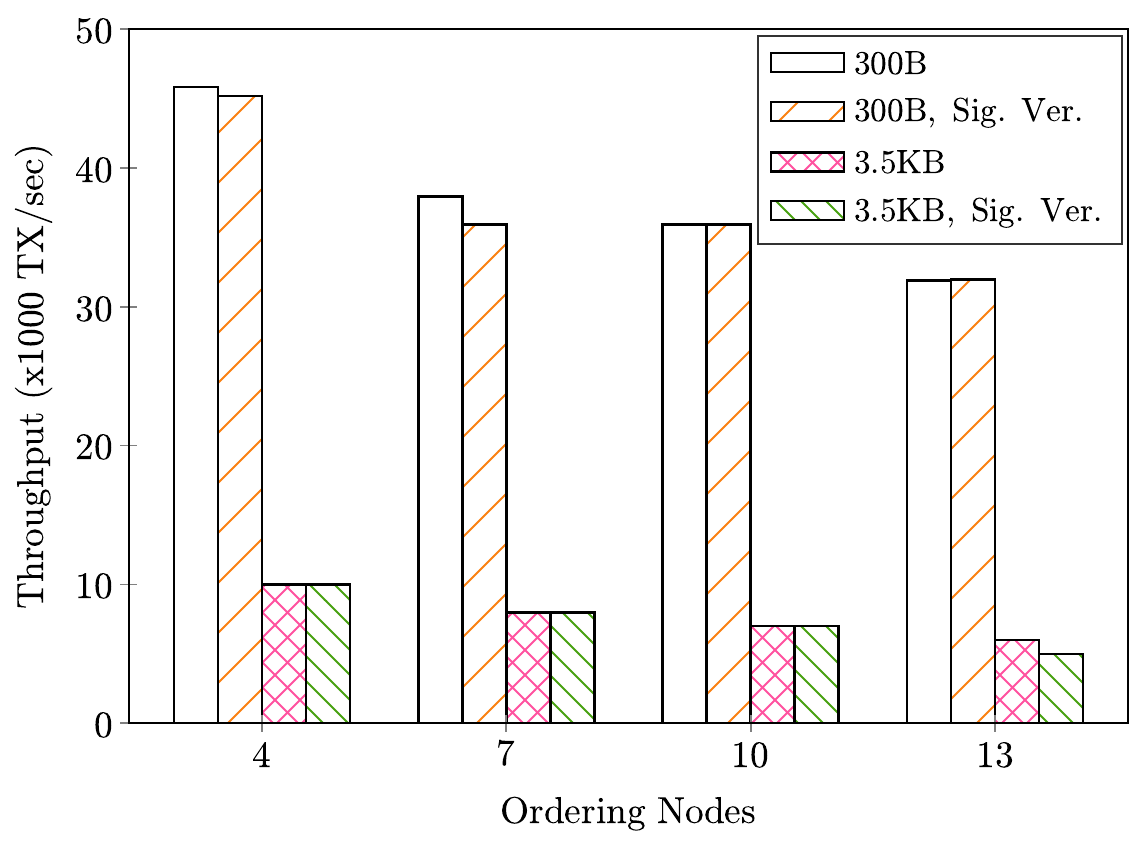}
    \caption{Fabric orderer throughput with varying numbers of nodes for 300~B and 3.5~KB transactions, with and without signature verification, single data center.}
    \label{fig:experiment_fabric_throughput}
    \Description{Fabric orderer throughput with varying numbers of ordering nodes}
    \end{subfigure}

    \caption{Arma's throughput under various workloads and Fabric orderer comparison.}
    \label{fig:arma_performance2}
\end{figure*}

\textbf{Impact of Transaction Size.}
Figure~\ref{fig:experiment_arma_tx_size} demonstrates Arma's throughput for varying transaction sizes and numbers of parties, using two shards. As transaction size grows, network and memory usage increase. Furthermore, size-limited blocks can accommodate fewer transactions. Thus throughput decreases, and for large transactions, the throughput differences become small.

\textbf{Resource Utilization.}
Table~\ref{table:resource-utilization} presents an analysis of the system's resource utilization footprint. Routers receive and transmit the full transaction bandwidth $B$, and are potentially compute intensive as they process and validate each transaction. Primary batchers' input bandwidth is $\approx B/|S|$ and output bandwidth is $\approx B|P|/|S|$, as they disseminate batches to $|P|-1$ secondary batchers and one assembler. Secondary batchers' input bandwidth is $\approx 2B/|S|$, and output bandwidth is $\approx B/|S|$. Batchers persist to disk at rate $\approx B/|S|$ (but may be periodically pruned). Assemblers receive and persist all transactions, yet in a batched format. They consume the most storage, persisting at rate $\approx B$. Assemblers are required to serve blocks to committers. The consenter is the lightest component, as expected.

\begin{table}[t]
\begin{tabular}{@{}lccccc@{}}
\toprule
\textbf{Metric}     & \textbf{R} & \textbf{Bp} & \textbf{Bs} & \textbf{C} & \textbf{A} \\ \midrule
cpu                 & 57\%       & 19\%        & 23\%        & 0.3\%        & 3\%        \\
memory (GB)         & 2.3        & 1.8         & 1.4         & 1.1        & 1.9        \\
disk write (MBps)   & 0.02          & 51          & 51          & 0.1        & 100         \\
network recv (MBps) & 119         & 59          & 111          & 0.1       & 105         \\
network send (MBps) & 132         & 216          & 57          & 0.3        & 105         \\ \bottomrule
\end{tabular}
\caption{Resource utilization of Arma. Load: 320K TPS, 300B TX size; with: 4 parties, 2 shards.}
\label{table:resource-utilization}
\end{table}

\textbf{Impact of Failures.}
As shown in Figure~\ref{fig:experiment_arma_fail}, the system is resilient to failures, with the impact on throughput varying according to the party role.
Stopping the consensus leader (Party~1) temporarily halts throughput until a new leader is elected. Stopping a shard primary (Party~2 or~3) temporarily reduces the throughput by $\frac{1}{|S|}$ (half, with two shards), until a new primary is elected.
Stopping a non-primary follower (Party~4) has no impact on performance.

\textbf{Verification of Signatures in Arma.}
To compare Arma and Fabric's ordering service, and to isolate the impact of Arma's architectural changes, we initially conducted experiments on both systems with client signature verification disabled. However, to evaluate the overhead of signature verification, we also performed an additional set of experiments with signature verification enabled.
We conducted several 4-party, 2-shard experiments within a single data center. As expected, enabling client signature verification significantly increased the computational load on the routers. CPU utilization on each router machine reached 94\%, and system throughput decreased from the baseline of 420K TPS (see Figure~\ref{fig:arma_sdc}) to 350K TPS. Replacing the router's machine with a 64-vCPU machine increased throughput to 360K TPS while maintaining a CPU utilization of 92\%. Using a 128-vCPU machine restored throughput to the baseline level of 420K TPS without signature verification, while reducing the router's CPU utilization to 67\%.

\textbf{Impact of Batching Parameters.}
An important parameter for performance is the number of TXs per block. We use 10,000, which translates to $\approx$3MB blocks, at $\approx$40 blocks/s at the assembler ($\frac{1}{|S|}$ at the shards, for $\approx$400K TPS). When submission rate is low and blocks are not filled, we cut blocks using a timeout that limits the latency as required by the business use-case. Similarly, the consensus cluster also uses a timeout to govern when decisions are cut (both set to 500ms in the experiments above). It is possible to tune these parameters for different scenarios, for example, in a 4-party 2-shard setting deployed on a single data center, setting the batching timeouts to 20ms yields a latency of $\approx$100ms at a load of 100K TPS, and $\approx$200ms at a load of 420K TPS. Tuning these parameters heavily depends on the infrastructure and business goals. A mechanism that adapts these parameters to the load automatically is left to future work.

\subsection{Fabric Ordering Service}
\label{sec:fabric-orderer}

To better understand the performance achieved by Arma, we compare it with the Hyperledger Fabric SmartBFT ordering service~\cite{Androulaki2018, SmartBFT}. 
Figure~\ref{fig:experiment_fabric_throughput} presents the throughput of the Fabric ordering service for varying numbers of ordering nodes within a single data center. The experiments evaluate the impact of transaction size and signature verification using 300~B (typical Chaguar TX, short identities) and 3.5~KB transactions (typical Fabric TX, with certificates).
For 300-Byte transactions without signature verification, Fabric achieves up to 45K~TPS, and approximately 10K~TPS for 3.5~KB transactions. Signature verification increases the CPU utilization but does not change the results by much. Throughput gradually decreases as the number of ordering nodes increases for both transaction sizes. The results show that even for 300~B transactions, Arma achieves a $\approx 10\times$ higher throughput than Fabric ($45K \rightarrow 420K$ TPS); this is the contribution of the architectural changes that allow more resources to be deployed. Moreover, we note that Fabric does not support small signed transactions (see Section~\ref{sec:background}), whereas  Arma (and Chaguar) does. 
Accounting for that, the smaller transactions give a further $\approx 4\times$ advantage ($10K \rightarrow 45K$ TPS), and $\approx 40\times$ in total ($10K \rightarrow 420K$ TPS).

These results show that Arma utilizes the available hardware resources more efficiently. Let us compare a 4-party setup, with signature verification, using identical machines (32 vCPU). Fabric yields $\approx$10K TPS using one machine per party (org), whereas Arma yields $\approx$350K TPS using five machines per party (a router, two batchers, a consenter and an assembler). Thus, Fabric's efficiency is $10$K, whereas Arma's efficiency is  $350K/5=70K$  (TPS/machine/party). Even if Fabric used Chaguar's small TXs the gap is still significant: 45K vs. 70K (TPS/machine/party).

\section{Related Work}
\label{sec:related}

\textbf{Performance and architecture of Hyperledger Fabric.}
The scalability limitations of Hyperledger Fabric have been extensively analyzed in prior work.
Early benchmarking studies identify the validation and commit phases as primary bottlenecks and relate Fabric's execute--order--validate model to classical database concurrency control mechanisms.
A series of optimizations improve performance within this architecture, including FastFabric~\cite{fastFabric}, which reduces redundant checks and improves caching, and hybrid execution models such as XOX~Fabric~\cite{xox}.
More recent work explores more fundamental architectural changes, such as Sparse~Peers~\cite{sparsePeer} and transactional dependency analysis~\cite{txper}, demonstrating that rethinking the roles of Fabric components is necessary to surpass the performance limits of monolithic designs.
Chaguar builds on this line of work by proposing an end-to-end re-architecture of Fabric's execution, ordering, and validation pipeline, demonstrating that permissioned blockchains can be engineered to support national-scale transactional workloads~\cite{fabricx_sigmod}.

\textbf{Ordering services in permissioned blockchains.}
Within Fabric, the ordering service has evolved from crash fault-tolerant designs based on Kafka~\cite{kafka} and Raft~\cite{Raft} to Byzantine fault-tolerant (BFT) ordering using SmartBFT~\cite{SmartBFT}.
While these BFT orderers provide strong resilience guarantees, they retain a monolithic structure in which each ordering node executes all protocol stages and disseminates full transaction payloads, limiting throughput and scalability.
This paper introduces a scalable BFT ordering protocol specifically designed to overcome these limitations by separating transaction dissemination from consensus, restricting agreement to compact batch metadata, and distributing processing across multiple machines per administrative domain.
The Chaguar Orderer is a concrete realization of these ideas within Fabric, preserving block format and APIs while fundamentally re-architecting the ordering layer as a scalable service.

\textbf{Byzantine fault-tolerant consensus.}
Byzantine fault-tolerant (BFT) consensus forms the foundation of many dependable distributed systems.
Classical leader-based protocols provide safety and liveness under partial synchrony but often suffer from limited scalability due to leader bottlenecks and sequential protocol stages.
Recent research has explored alternative designs in this space.
Mir-BFT~\cite{Mir-BFT} uses multiple concurrent leaders, while HoneyBadgerBFT~\cite{Honey} has no leader and lets all nodes propose in parallel.
Elpis~\cite{elpis} proposes a multi-leader consensus protocol under the XFT fault model, leveraging commutativity to improve performance while relaxing adversarial assumptions.
EESMR~\cite{eesmr} focuses on reducing the energy and communication overhead of BFT-SMR by optimizing the steady state.
Banyan~\cite{banyan} revisits rotating-leader BFT protocols and introduces a fast path to reduce latency, evaluating the design in wide-area deployments.
These works primarily optimize consensus protocols, whereas our focus is on scaling the ordering service as an integral component within a larger transaction processing pipeline.

\textbf{Geo-distributed and wide-area Byzantine networks.}
Achieving low latency and high throughput under Byzantine faults in geo-distributed settings has also been the subject of recent research.
Spider~\cite{spider} introduces a geo-replicated architecture that leverages cloud fault domains and reliable group-to-group communication to simplify system design while maintaining strong consistency.
Recent work such as Mercury~\cite{mercury} further explores fast wide-area Byzantine replication.
Red~Belly~\cite{red-belly} scales to hundreds of geo-distributed consensus participants.
In contrast to these systems, which focus on general-purpose service replication, the Chaguar Orderer is designed specifically for scalable transaction ordering and its integration with downstream validation and commit stages in a blockchain setting.

\textbf{Decoupled dissemination and scalable ordering.}
A key theme in recent high-performance consensus systems is the separation of transaction dissemination from agreement.
Narwhal~and~Tusk~\cite{NarwhaleAndTusk} introduce a DAG-based mempool abstraction that enables consensus to operate on small metadata objects rather than full transactions, significantly improving throughput under faults.
It is paired with HotStuff~\cite{HotStuff} or with the asynchronous Tusk protocol for consensus.
Arma adopts similar principles but applies them as a permissioned blockchain ordering service, combining separation of concerns, pipelined execution, and sharding while maintaining compatibility with an existing execution and validation stack.

\section{Conclusion}
\label{sec:conclusion}

The new Chaguar ordering service utilizes the novel Arma BFT ordering protocol and achieves a two orders of magnitude performance boost over the existing Hyperledger Fabric ordering service that uses SmartBFT. It does so by employing three design principles: (i) separating transaction dissemination from consensus, ordering only the hashes of batches of transactions, (ii) parallelization through pipelining and sharding of transaction processing, and (iii) using small transactions by eliminating the inclusion of multiple certificates in each transaction. Arma is a BFT protocol that is censorship-resistant and is suitable for enterprise use cases where organizations do not necessarily trust each other. As our evaluation demonstrates, the new ordering service has the performance to support both national and international payment systems. Our evaluation makes clear that both the reduction in message size and the architectural decomposition are essential for reaching the performance demonstrated.

At the load projected for the target applications of the Chaguar platform, storage accumulates at a rate of $\approx$2.5TB per day, per 100K TPS. Future work on the ordering service includes smart storage management solutions to address this challenge, for example by pruning and snapshotting the assembler ledgers. Additional future challenges include protecting the routers from overload, and designing back-pressure mechanisms to protect downstream elements from overload.

\begin{acks}
We thank Moran Abilea for help with running the experiments in the evaluation, and Liran Funaro for helpful discussions and support throughout the development of Arma.
\end{acks}

\bibliographystyle{ACM-Reference-Format}
\bibliography{references}

\end{document}